\documentclass[journal]{vgtc}                     

\onlineid{5964}

\vgtccategory{Research}

\title{Co-DATA: Co-scheduling Data and Tasks for Locality-Aware Particle Tracing on GPUs}

\author{%
  \authororcid{Yongfeng Qiu}{0009-0004-3827-8814},
  \authororcid{Thomas Peterka}{0000-0002-0525-3205},
  \authororcid{Han-Wei Shen}{0000-0002-1211-2320},
  and \authororcid{Hanqi Guo}{0000-0001-7776-1834}
}

\authorfooter{
  \item Yongfeng Qiu, Han-Wei Shen, and Hanqi Guo are with The Ohio State University. E-mail:
\{qiu.722|shen.94|guo.2154\}@osu.edu.
  \item Thomas Peterka is with Argonne National Laboratory. E-mail: tpeterka@mcs.anl.gov
}

\abstract{%
\textcolor{myred}{This paper presents Co-DATA, a GPU particle-tracing algorithm that dynamically groups and reschedules particle tasks according to the vector-field regions required during integration, allowing multiple particles to reuse field data stored in fast on-chip memory. Particle tracing repeatedly interpolates a vector field to advance particles from prescribed seed positions. The naive GPU parallelize-over-particles (POP) implementation assigns one particle to one GPU thread, causing nearby particles to fetch overlapping vector-field samples frequently from GPU global memory. As numerical integration progresses, initially nearby particles can separate into different spatial regions, causing neighboring GPU threads to request less overlapping vector-field data and reducing cross-particle data locality. Co-DATA associates particles requiring the same field region and assigns each particle group to an available persistent thread block. The persistent thread block accesses the required field data through either cooperative shared-memory staging or texture-unit access and then advances the associated particles in parallel. Experiments using Euler and RK4 integration on multiple scientific vector fields and two NVIDIA GPUs show maximum speedups of 10.22$\times$ over a naive one-thread-per-particle CUDA implementation and 32.63$\times$ over a state-of-the-art third-party particle-advection library. Co-DATA achieves 28.30\% of the GPU's theoretical peak floating-point performance, compared with only 2.09\% for the naive GPU POP.}
}


\teaser{
  \centering
  \includegraphics[width=\textwidth]{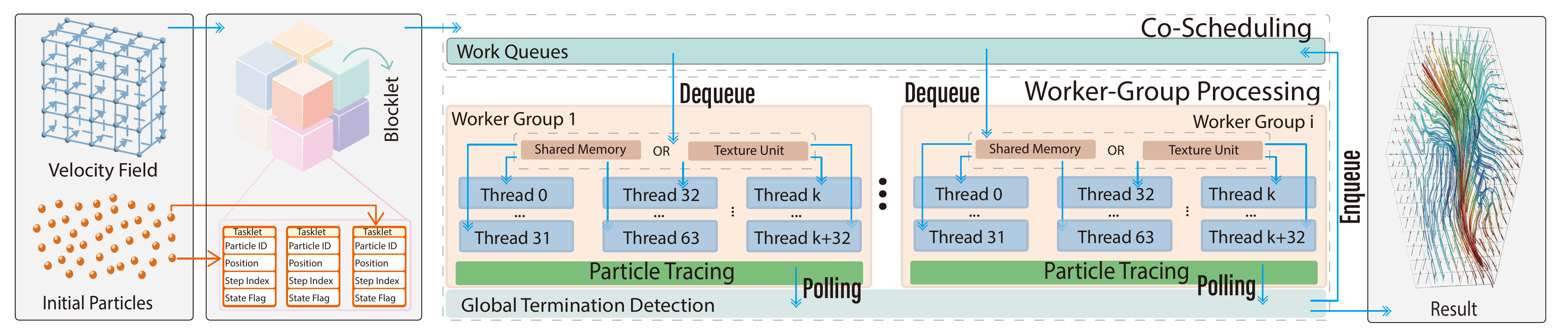}
  \caption{%
  	\textcolor{myred}{Co-DATA particle-tracing workflow. Co-DATA partitions the vector field into spatial regions, namely blocklets, and represents the integration state of each initial particle as a tasklet. Work queues assign blocklets and associated tasklets to persistent GPU worker groups. Each worker group accesses vector-field data through either shared-memory staging or the texture unit and advances the assigned tasklets by numerical integration. Completed tasklets produce particle-tracing results, while unfinished tasklets are associated with destination blocklets and returned to the work queues.}
  }
  \label{fig:workflow}
}

\graphicspath{{figs/}{figures/}{pictures/}{images/}{./}} 

\usepackage{tabu}                      
\usepackage{booktabs}                  
\usepackage{lipsum}                    
\usepackage{mwe}                       
\usepackage{ccicons}                   

\usepackage{mathptmx}                  
\usepackage{amsmath}
\usepackage{algorithm}
\usepackage{algpseudocode}
\usepackage{amssymb}
\usepackage{tikz}
\usepackage{multirow}
\usepackage{tcolorbox}
\usepackage{xcolor}

\definecolor{myred}{RGB}{0, 0, 0}

\newcommand{\RNum}[1]{\uppercase\expandafter{\romannumeral #1\relax}}

\newtcolorbox{observation}{
    colback=gray!10,
    colframe=black,
    boxrule=0.5pt,
    arc=0pt,
    left=6pt,
    right=6pt,
    top=4pt,
    bottom=4pt,
    width=\linewidth,
    before skip=6pt,
    after skip=8pt
}

\begin{document}



\firstsection{Introduction}
\maketitle

Particle tracing, which generates trajectories by tracing massless particles seeded in a vector field through a sequence of numerical integration steps, is a fundamental operation for flow visualization and analysis \cite{peterka2011study, yenpure2023state, crane1999streamline, kruger2005particle}. For flow analysis, particle trajectories reveal transport patterns in scientific and engineering applications, including ocean currents \cite{grossi2020predicting, shadden2005definition}, aerodynamic flows \cite{wang2021flow}, atmospheric circulation \cite{bozorgmagham2013real}, and combustion processes \cite{hessel2009pathline}.
For flow visualization, particle tracing generates geometric representations, such as streamlines \cite{preuss2020discrete, peng2011mesh}, pathlines, and Finite-time Lyapunov exponent (FTLE) fields\cite{shadden2005definition,sagrista2020visual}, that depict the structure and evolution of flow fields.

Particle-tracing performance controls feedback latency and analysis throughput in interactive, in situ, and dense flow-analysis workflows. First, interactive flow exploration repeatedly recomputes trajectories after changes to seed placement and integration parameters \cite{burger2007interactive,kruger2005particle}. Second, in situ flow analysis computes trajectories while simulation data remain available in memory and therefore adds particle-advection work to the simulation workflow \cite{binyahib2019situ}. Third, dense streamline and FTLE computations trace large particle sets to resolve spatial flow structures, causing particle-advection cost to limit the attainable sampling density and number of explored configurations \cite{peterka2011study,shadden2005definition}.

The naive GPU parallelize-over-particles (POP) strategy, which assigns one particle to one GPU thread \cite{camp2012parallel, binyahib2019lifeline}, exposes abundant particle-level parallelism but requires each thread to access the vector field independently, leaving three performance problems gaps: (1) decreasing spatial locality during particle integration, (2) global-memory access latency during vector-field sampling, and (3) workload imbalance across particle trajectories. First, numerical integration continuously updates particle positions, causing initially nearby particles to move into different spatial regions and reducing the overlap among vector-field regions requested by neighboring GPU threads. Second, every POP thread independently fetches the velocity samples required for interpolation from GPU global memory, causing particle integration to stall while waiting for field data. Third, different trajectory lengths, spatial paths, and termination times assign unequal amounts of work to GPU threads.

Modern GPU hardware provides mechanisms that POP algorithms do not fully exploit. Although CUDA thread-block cooperation and shared memory enable threads to reuse field samples and redistribute particle work within a block, state-of-the-art GPU particle-advection systems based on POP achieve only a small fraction of the theoretical FP32 peak. On the NVIDIA GeForce RTX 5070 Ti Laptop GPU, CUDA POP reaches less than 5\% of the theoretical FP32 peak.

Although GPU shared memory and locality optimizations provide a promising foundation for reducing POP memory costs, existing particle-tracing methods address only some of the three POP problems. Kr{\"u}ger et al. \cite{kruger2005particle} retained particle states and performed particle integration on the GPU, eliminating repeated particle-state transfers between the CPU and GPU. The GPU particle engine provided no cross-particle coordination for field-data access. Bu{\ss}ler et al. \cite{bussler2011interactive} performed tetrahedral-cell location entirely on the GPU and used texture memory to cache irregular reads from time-varying unstructured meshes. Hardware-managed texture caching provided no explicit field-data sharing among particle tasks. Chen et al. \cite{chen2015fast} dynamically reorganized particles into spatially coherent bundles to improve GPU memory coherence on time-varying unstructured meshes. Coherent particle bundles provided neither software-managed field-data sharing nor dynamic work assignment for unequal particle trajectories.

In our observation, a fundamental gap arises because particles that are spatially coherent at initialization can progressively diverge across vector-field regions during numerical integration, weakening the spatial coherence required for effective CUDA shared-memory reuse.  A field region loaded into shared memory produces reuse only when multiple particles sample the resident region before replacement. Reduced spatial coherence decreases the number of particle tasks served by each shared-memory field load and consequently reduces the performance benefit of shared-memory reuse. Although flow-visualization applications commonly trace dense particle sets to compute streamlines, pathlines, and FTLE, nearby particle positions initially produce spatial coherence because neighboring particles request overlapping vector-field regions. Every integration step changes particle positions, and the updated positions determine the vector-field regions required by the next integration step. 

To address the changing vector-field access patterns caused by trajectory divergence, Co-DATA explores a novel algorithm built on the \textit{tasklet}, \textit{blocklet}, and \textit{worker group} abstractions for coordinated scheduling of vector-field data and particle-integration tasks. Particle tracing combines fixed spatial organization of regular-grid field samples with particle positions that change across integration steps. Co-DATA reformulates independent particle execution as cooperative task--data-centric execution. A \textit{tasklet} represents the current integration work for one particle. A \textit{blocklet} represents one fixed, axis-aligned spatial partition of the three-dimensional regular-grid vector field; the evaluated default configuration contains $8\times8\times8$ interior field samples per blocklet. A \textit{worker} represents one persistent CUDA thread block assigned to process one blocklet and a bounded batch of associated tasklets. Dynamic association groups tasklets requiring the same blocklet and assigns every blocklet--tasklet batch pair to one worker group. Blocklet-indexed particle lists maintain tasklet--blocklet associations without physically reordering particle states in global memory. A device-side work queue dynamically assigns blocklets with associated tasklets to available worker groups.

This paper proposes a task--data co-scheduling execution model specifically for particle tracing on regular-grid vector fields. Co-DATA organizes particle-integration tasks, vector-field regions, and persistent CUDA thread blocks through the tasklet, blocklet, and worker group abstractions. Co-DATA retains the numerical integration scheme, integration step size, trilinear interpolation, and particle-termination criteria of the POP baseline. Co-DATA changes the assignment of tasklets to worker groups and the temporary storage location of field samples associated with each blocklet. Particle states and the complete vector field remain in global memory, and every worker group copies the vector-field samples associated with the assigned blocklet into shared memory without modifying field values. 

\textcolor{myred}{This work validates the method's effectiveness for particle tracing. Experiments are conducted on an NVIDIA laptop RTX 5070 Ti with 12 GB of VRAM and an NVIDIA A100 with 40 GB of HBM2 memory. The evaluation on five real scientific datasets and three different visualization applications shows speedups of up to $10.22 \times$ over the naive global-memory POP baseline (GM-POP).} In summary, the contributions of this paper are manifold:
\begin{itemize}
    \setlength{\parskip}{0pt}
    \item We propose Co-DATA, a task--data co-scheduling algorithm for GPU particle tracing on regular-grid vector fields, which dynamically groups tasklets by the blocklets they require and assigns each blocklet--tasklet batch to a persistent worker group that reuses the staged field data;
    \item We propose an initial blocklet density rule for selecting between POP and Co-DATA according to the average number of particles per initially nonempty blocklet;
    \item We evaluate Co-DATA across different scientific datasets, problem settings, experimental configurations, and GPU platforms.
\end{itemize}

\section{Related Work}
We review prior work on parallel particle tracing, locality-aware particle scheduling, and GPU shared-memory task scheduling.

\subsection{Parallel Particle Tracing}

Particle tracing \cite{peterka2011study, mcloughlin2010over, post2003state, ueng1996efficient} computes integral curves of a vector field by numerically solving an ordinary differential equation (ODE) from prescribed seed positions. For a steady vector field $\mathbf{v}(\mathbf{x})$, a streamline $\mathbf{x}(s)$ satisfies $d\mathbf{x}(s)/ds=\mathbf{v}(\mathbf{x}(s))$ with $\mathbf{x}(0)=\mathbf{x}_0$, where $\mathbf{x}_0$ denotes the seed position and $s$ denotes the integration parameter. Numerical integration approximates the ODE at discrete positions. The explicit Euler method advances a steady-field particle with one vector-field evaluation, whereas the classical fourth-order Runge--Kutta method uses four vector-field evaluations.

Existing GPU particle tracing techniques are broadly categorized into four categories \cite{camp2010streamline, pugmire2009scalable, binyahib2020parallel, yenpure2023state, wang2025situ}: parallelize-over-particles (POP), parallelize-over-data (POD), hybrid, and neural-network categories. First, POP assigns particle trajectories to processing elements and supplies required vector-field data to the assigned particle computations. A single-GPU POP implementation commonly assigns one particle to one GPU thread when the complete vector field is residing in GPU memory. Second, POD partitions the vector field among processing elements and transfers a particle task to the processing element that owns the vector field partition that contains the current particle position. Third, hybrid strategies combine partitioned vector-field ownership with dynamic distribution of particle tasks among processing elements. Last, the neural network method solves the problem of frequent access between particles and data through training and learning.

Although POP provides direct particle-level parallelism without particle migration between processing elements, every particle independently determines both the vector-field accesses and the amount of trajectory work. B{\"u}rger et al. \cite{burger2007interactive} extended GPU particle tracing to pathlines and streaklines by asynchronously streaming time-varying vector-field data to the GPU, illustrating that particle execution still depends on supplying the field data required by independently advancing trajectories. Binyahib et al. \cite{binyahib2020parallel} applied POP to in situ particle tracing and explicitly quantified vector-field loading costs for distributed particle tasks, showing that field-data movement remains a significant component of POP execution. Pugmire et al. \cite{pugmire2009scalable} expressed POP particle tracing through data-parallel primitives on multicore CPUs and NVIDIA GPUs, preserving independent particle advancement as the fundamental unit of parallel work.

Compared with POP, POD adopts a different strategy by keeping vector-field blocks on fixed processing elements and moving particles to the processing elements that own the required blocks. The fixed data ownership avoids repeated redistribution of the vector field, but particle trajectories can repeatedly cross partition boundaries and produce uneven work across spatial partitions. Wang et al. \cite{wang2025parallelize} measured process participation and particle movement in POD execution and identified block-entry overhead, block-exit overhead, and repeated circulation between vector-field blocks as major performance costs. A separate study by Wang et al. \cite{wang2025situ} estimated block popularity from test-particle trajectories and used the estimated workloads to guide in situ block assignment and duplication. The in situ workflow performs test-particle advection and constructs a global flow map before assigning vector-field blocks for production advection.

Hybrid particle tracing relaxes fixed ownership by allowing both vector-field data and particle work to move when local imbalance exceeds the cost of redistribution. The added flexibility can reduce persistent imbalance in distributed executions, but every redistribution decision must account for workload estimation, data replication, particle transfer, and communication cost. Demiralp et al. \cite{demiralp2022performance} gave every distributed process access to neighboring vector-field blocks and redistributed particles through two local diffusive load-balancing algorithms driven by neighborhood workloads. Xu et al. \cite{xu2022reinforcement} used online reinforcement-learning agents to donate vector-field blocks and particles from overloaded processes to underloaded processes based on a high-order workload estimator and a communication-cost model. Every reinforcement-learning donation decision evaluates the predicted workload change together with the transfer cost of both vector-field blocks and particles. 

Even neural-network particle-tracing surrogates \cite{sahoo2022neural, jakob2020fluid, xi2023neural} have recently become an active approach for accelerating trajectory inference; recursive inference over short flow-map intervals accumulates position error along long trajectories. Most neural network methods use particles introduced at different times and supply each predicted interval endpoint as the starting position for the next interval. Local prediction errors consequently propagate through all remaining intervals. 
Han et al. \cite{han2022exploratory} trained a deep neural network on Lagrangian flow maps and predicted particle positions with a fixed model footprint and rapid GPU inference. Han et al. \cite{han2024interactive} later evaluated particle-tracing neural networks across two-dimensional and three-dimensional, time-varying vector fields and reported substantial inference-time and memory reductions relative to flow-map interpolation.

\subsection{Locality-Aware Particle Scheduling}
To alleviate latency bottlenecks caused by irregular access, GPU coalescing is widely adopted as a core acceleration strategy across various domains. The key idea of GPU coalescing is to dynamically reorganize, sort, or buffer irregular tasks so that threads within the same warp execute coherent instructions and access adjacent memory blocks. 

GPU coalescing has been widely applied in domains with highly irregular workloads, where restoring execution coherence is essential for improving GPU efficiency. For instance, in domains characterized by extreme irregularity, such as graph processing \cite{shi2018graph, merrill2012scalable} and sparse matrix computations \cite{bell2008efficient, steinberger2017globally}, workloads are typically reorganized into specialized formats or warp-centric groups to restore coalesced memory transactions. Similarly, GPU-accelerated databases \cite{he2008relational} and sparse neural networks \cite{gale2020sparse} frequently employ query grouping and warp-aggregated operations to transform scattered memory accesses into dense, coalesced blocks.

Spatial particle reordering improves field-data locality by arranging particles with nearby field accesses contiguously, but sorting cost and trajectory separation limit the duration of the improved locality. Hoffmann et al. \cite{hoffmann2024accelerating} assigned atmospheric particles to meteorological grid boxes and reordered particle arrays with a GPU key--value sort in the Lagrangian transport model. The reordered layout increased cache reuse when multiple particles accessed the same or neighboring grid boxes. As particle trajectories moved particles across grid boxes, the correspondence between particle-array order and field-access locality weakened, requiring repeated sorting to restore spatial locality.

\textcolor{myred}{Particle packets and coherent particle bundles trade continuous particle-group maintenance for higher execution and field-access coherence. Hentschel et al. \cite{hentschel2015packet} packed active streamline particles into SIMD groups on multicore CPUs and repacked partially occupied groups during integration to increase SIMD-lane utilization. Chen et al. \cite{chen2015fast} dynamically reorganized particles into spatially coherent bundles during GPU advection over time-varying unstructured meshes, allowing particles within one bundle to share coherent cell-search and field-access behavior.}

Space-filling-curve particle layouts improve hardware-managed cache locality for spatially indexed particle operations without explicitly managing vector-field reuse inside a CUDA thread block. Vaidhynathan et al. \cite{vaidhynathan2023memory} reordered CFD--DEM particle arrays through Morton ordering over uniform-grid and k-d-tree partitions. Morton ordering placed spatially neighboring particles near one another in memory and accelerated neighbor-list construction and particle-data exchange across shared-memory and distributed-memory executions. The Morton layout changes particle memory order but does not explicitly stage a spatial field region for reuse by a group of particle-integration tasks.

\subsection{GPU Shared-Memory Task Scheduling}

Data-aware GPU task scheduling increases input reuse by ordering tasks around common data, but current runtime methods manage GPU device-memory residency rather than thread-block shared-memory residency. Gonthier et al. \cite{gonthier2023taming} represented tasks and shared inputs as a bipartite graph and grouped tasks with similar data requirements into execution packages. The implementation reduced host--device transfers for independent linear-algebra and sparse-matrix tasks under a bounded GPU-memory capacity. The scheduling unit remains a runtime task, and the managed data remain allocations in GPU device memory.

\textcolor{myred}{Spatially region-based task scheduling improves data locality by processing tasks that access the same data region together, but existing examples do not coordinate particle-tracing tasks around shared-memory-resident vector-field data. Navr\'{a}til et al. \cite{navratil2007dynamic} queued rays at scene regions whose geometry fit in the available cache and scheduled intersection work for the resident region. PIConGPU groups particles according to fixed spatial cell regions, stores each regional particle group in particle-frame lists, and maps each spatial region to one GPU thread block \cite{burau2010picongpu}.}

Persistent GPU worker groups support dynamic assignment of irregular tasks, but device-side queues and fixed resident resources introduce workload-dependent scheduling costs. Turimbetov et al. \cite{turimbetov2024gpu} evaluated discrete and persistent kernels for irregular breadth-first search and dynamically activated additional GPUs through GPU-initiated work offloading. Persistent kernels performed best when each iteration exposed insufficient parallelism for discrete kernels. Low-compute work exposed callback and queue overhead. Zheng et al. \cite{zheng2024gpu} transformed rendering programs into GPU coroutines and evaluated wavefront and persistent-thread schedulers for path tracing and signed-distance-field rendering. The persistent-thread scheduler retained task state and selected continuation work on the GPU without organizing tasks according to a shared-memory-resident vector-field region.

\section{Methodology}
This section describes how Co-DATA converts particle tracing into blocklet-associated GPU work to enable persistent worker groups to share field data across tasklets that require the same spatial region. As illustrated in \Cref{fig:workflow}, Co-DATA decomposes particle trajectories into blocklet-bounded tasklets and schedules tasklets according to the vector-field blocklets required for integration.

\subsection{Overview of Co-DATA Model}
The Co-DATA paradigm builds a model centered on a fundamental tuple consisting of a tasklet $T_i$,  a blocklet $B_j$, and a worker group $W_k$. 

To clearly describe our formulation, we first define the two fundamental entities in scientific visualization: \textit{data} and \textit{tasks}. Particle tracing contains a vector-field dataset and a set of particle-integration tasks. The vector field stores a three-component velocity at every point of a three-dimensional regular grid. A particle-integration task traces a particle from a seed position through the vector field until the particle reaches a termination condition. Co-DATA refines the vector field and particle-integration tasks into blocklets and tasklets and assigns blocklets to persistent GPU worker groups. We next refine these definitions into the more fundamental execution units used by Co-DATA: tasklets, blocklets, and worker groups.

\textbf{Tasklet.} A tasklet is defined as a localized task segment whose spatial extent and execution lifecycle remain strictly confined to a single blocklet. A tasklet, therefore, represents the basic granularity for task scheduling in Co-DATA. For example, in particle tracing, a tasklet represents the current integration work for one particle. The logical tasklet state comprises a particle identifier, a current position, and an integration-step index. The runtime stores the position and step index in a particle-state array and places the particle identifier in a blocklet-indexed list. Reaching the maximum step count, leaving the vector-field domain, or entering a region below the velocity threshold completes the tasklet.

\textbf{Blocklet.} A blocklet is defined as a spatially local data chunk obtained by partitioning the global data field. A blocklet serves as the basic granularity for data management. For particle tracing,  a blocklet represents one fixed, axis-aligned spatial partition of the three-dimensional regular-grid vector field. Partitioning divides the complete grid into non-overlapping blocklets containing at most $b_x \times b_y \times b_z$ interior grid samples. A blocklet identifier and fixed lower and upper spatial bounds uniquely identify every blocklet.

\textbf{Worker group.} A worker group represents a persistent GPU execution group responsible for processing blocklets and tasklets. A worker group receives one blocklet and a bounded batch of associated tasklets, cooperatively stages the ghost-padded blocklet data in shared memory, and integrates the tasklet batch from the resident field values. The worker group abstraction requires multiple synchronized GPU threads and execution group local on-chip memory accessible by every thread in the execution group. The NVIDIA CUDA mapping assigns one worker group to one CUDA thread block containing multiple CUDA warps and one thread-block-local shared-memory allocation.  A corresponding AMD mapping assigns one worker group to one work-group containing multiple wavefronts and uses Local Data Share (LDS) as work-group-local storage.

\begin{figure}[!htb]
    \centering
    \includegraphics[width=\linewidth]{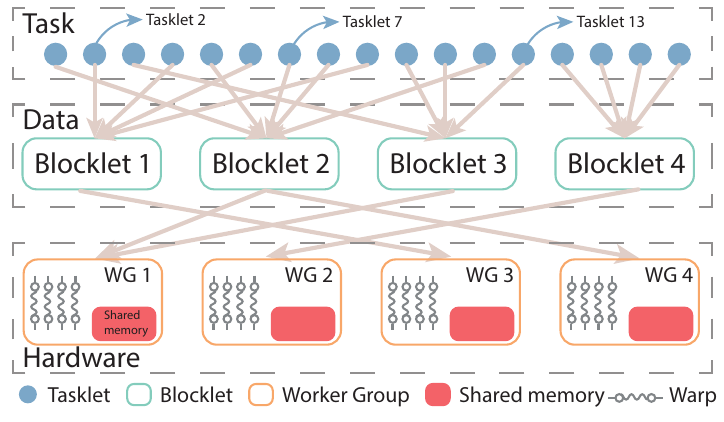}
    \caption{The binding relationship among tasklets, blocklets, and work groups in Co-DATA. Each tasklet belongs to exactly one blocklet, while one blocklet may contain multiple tasklets.}
    \label{fig:rule}
\end{figure}

\textbf{Blocklet-Tasklet-Worker group Binding Rules.} Co-DATA enforces three runtime binding rules. First, every tasklet is associated with exactly one blocklet according to the current particle position. Second, multiple tasklets may be associated with the same blocklet, allowing one staged field region to serve multiple particle integrations. Third, one worker group processes one blocklet and one bounded batch of associated tasklets at a time, while blocklets and worker groups form a dynamic many-to-many relationship over the complete execution. Multiple workers may concurrently process the same blocklet through disjoint tasklet batches. A tasklet crossing a blocklet boundary becomes associated with the destination blocklet, and an associated tasklet set exceeding the worker group batch capacity requires multiple worker group visits. As shown in \Cref{fig:rule}, the top layer represents tasklets organized within blocklets, and the bottom layer represents the underlying hardware work groups. The arrows indicate the runtime assignment between blocklets and work groups.

\textbf{Co-DATA Workflow.} \textcolor{myred}{The end-to-end Co-DATA workflow takes a regular-grid vector field and seed particles as input and produces particle trajectories. Initialization partitions the vector field into blocklets, creates one tasklet for every seed particle, and associates each tasklet with the blocklet containing the seed position. GPU worker groups advance the particle tasks, and the recorded particle positions form the output trajectories. The scheduling flow distributes blocklet-associated tasklets among persistent worker groups through multiple multiple-producer, multiple-consumer (MPMC) work queues. Initialization enqueues every blocklet containing at least one tasklet. Each worker group concurrently dequeues one blocklet and loads at most $M$ associated tasklets. A blocklet retaining tasklets beyond the loaded batch returns to a work queue before the worker group processes the loaded batch. Each loaded tasklet advances until completion or migration across a blocklet boundary. Tasklet migration updates the destination-blocklet association and conditionally enqueues the destination blocklet. An unsuccessful dequeue invokes a termination check: the worker group terminates when the global unfinished-tasklet count reaches zero and otherwise resumes queue polling. Within each worker group, the computing stage supports execution with or without shared-memory field staging. With shared memory staging, worker threads cooperatively load a blocklet and the required ghost samples into shared memory, then evaluate velocities through software trilinear interpolation. Co-DATA supports three field-access paths within a worker group: (1) shared-memory staging (default), where worker threads cooperatively load a ghost-padded blocklet and interpolate from the resident tile; (2) direct global-memory access, which disables staging and interpolates from the linear vector-field array; and (3) Texture3D access, which reads the eight interpolation corners from a CUDA array through integer-indexed surface reads on the texture/surface path. All three paths use the same FP32 software trilinear interpolation.  The appendix provides the implementation details.}

 \textcolor{myred}{A kernel launch creates multiple CUDA thread blocks, and every CUDA thread block independently executes Algorithm~\ref{alg:persistent_kernel} as one worker. Pending blocklets are distributed across multiple MPMC work queues to reduce contention on queue enqueue and dequeue counters. \textbf{Queue Control:} Lines 4--10 obtain one blocklet through \textsc{Dequeue}, which selects a queue from the queue collection $Q$ and attempts to retrieve a pending blocklet. An unsuccessful dequeue invokes \textsc{TerminationCheck}. A zero unfinished-tasklet count terminates the worker, and a nonzero unfinished-tasklet count returns control to the next dequeue operation. \textbf{Batch Assignment:} Lines 11--14 load at most $M$ tasklet identifiers associated with $B$ into $\mathcal{T}$ and enqueue $B$ when additional tasklets remain. Section~\ref{sec:blocklet_loading} describes the tasklet-batch representation, worker-local storage, and CUDA thread assignment. \textbf{Blocklet Processing:} Line 15 invokes Algorithm~\ref{alg:blocklet_processing} for $B$ and $\mathcal{T}$. Algorithm~\ref{alg:blocklet_processing} contains cooperative blocklet-field loading, tasklet computing, tasklet completion, and tasklet migration.}

\begin{algorithm}[H]
    \caption{Iterative Workflow of Co-DATA}
    \label{alg:persistent_kernel}
    \small
    \begin{algorithmic}[1]
        \State \textbf{Input:} MPMC blocklet work queues $Q$, tasklet-batch capacity $M$
        \State \textbf{Output:} Completed particle-tracing workload
        \While{\textbf{true}}
            \State $B \gets \textsc{Dequeue}(Q)$ \Comment{Obtain a blocklet from the queue collection}
            \If{$B=\textsc{Empty}$} \Comment{No blocklet was obtained}
                \If{\textsc{TerminationCheck}()} \Comment{Test global tasklet completion}
                    \State \Return
                \EndIf
                \State \textbf{continue} \Comment{Resume polling the work queues}
            \EndIf
            \State $\mathcal{T} \gets \textsc{LoadTaskletBatch}(B,M)$ \Comment{Load at most $M$ tasklet identifiers}
            \If{\textsc{HasPendingTasklets}$(B)$} \Comment{Detect tasklets outside the loaded batch}
                \State \textsc{Enqueue}$(Q,B)$ \Comment{Re-enqueue $B$ for the remaining tasklets}
            \EndIf
            \State \textsc{ProcessBlocklet}$(B,\mathcal{T})$ \Comment{Algorithm 2}
        \EndWhile
    \end{algorithmic}
\end{algorithm}

\subsection{Cooperative Blocklet Loading}
\label{sec:blocklet_loading}

\textcolor{myred}{Each worker group processes an assigned blocklet in two stages: a loading stage that stages the blocklet's field data in shared memory, and a computing stage that advances the associated tasklets. As shown in \Cref{fig:workflow}, Co-DATA uses shared memory to reuse vector-field samples across particles within the same blocklet, reducing repeated reads from global memory. After obtaining a blocklet, a worker group loads the associated particle tasklets and cooperatively copies the blocklet's field samples into shared memory. Worker threads then access the shared field samples during particle integration.}

\textbf{Global-Memory Runtime State.} The CUDA implementation realizes the MPMC scheduling model and blocklet--tasklet associations through four types of structures in GPU global memory. A vector-field array stores the complete regular-grid field, and a particle array stores the current state of every particle. A blocklet--tasklet association index maps every blocklet identifier to associated tasklet identifiers through 32 atomically updated list heads per blocklet and one next-index entry per tasklet. Multiple bounded MPMC work queues store pending blocklet identifiers. Each queue uses a work-item array, a sequence-number array, and atomic enqueue and dequeue position counters. The separate queue and association structures support concurrent scheduling and tasklet insertion without physically reordering particle states or allocating one particle array for every blocklet.

\textbf{Tasklet-Batch Loading.} The \textsc{LoadTaskletBatch} operation in Algorithm~\ref{alg:persistent_kernel} queries the blocklet--tasklet association index and places at most $M$ tasklet identifiers in worker-local shared memory. The first CUDA warp performs the index traversal, and a synchronization barrier exposes the loaded identifiers to every thread in the worker. The evaluated implementation uses $M=4,096$, causing 4,096 four-byte tasklet identifiers to consume 16~KiB. Tasklet identifiers beyond $M$ remain in the association index for subsequent processing. The supplemental material reports the tasklet-batch-capacity ablation.

Co-DATA enables shared-memory field staging by default and exposes field staging as a configurable execution step. The default staged path loads a ghost-padded blocklet into worker-local shared memory and serves subsequent interpolation requests from the resident tile. Disabling staging preserves blocklet--tasklet scheduling while performing interpolation directly from the complete vector field in global memory. Shared-memory staging provides a performance advantage only when blocklet-local reuse offsets cooperative loading, synchronization, and reduced resident-worker capacity. 

\begin{algorithm}[H]
    \caption{\textsc{ProcessBlocklet}}
    \label{alg:blocklet_processing}
    \small
    \begin{algorithmic}[1]
        \State \textbf{Input:} Blocklet $B$, tasklet batch $\mathcal{T}$
        \State \textbf{Output:} Completed tasklets and migrated tasklets
        \State \textsc{LoadFieldBlocklet}$(B)$ \Comment{Prepare field data for $B$}
        \ForAll{$T_i \in \mathcal{T}$ in parallel}
            \While{\textsc{Unfinished}$(T_i)$ and \textsc{Position}$(T_i) \in B$}
                \State \textsc{Integrate}$(T_i,B)$ \Comment{Advance one integration step}
            \EndWhile
            \If{\textsc{Complete}$(T_i)$}
                \State \textsc{CompleteTasklet}$(T_i)$ \Comment{Remove $T_i$ from further processing}
            \Else
                \State $B_{\mathrm{dst}} \gets \textsc{LocateBlocklet}(\textsc{Position}(T_i))$
                \State \textsc{Migrate}$(T_i,B_{\mathrm{dst}})$ \Comment{Associate $T_i$ with the destination blocklet}
            \EndIf
        \EndFor
    \end{algorithmic}
\end{algorithm}

\textcolor{myred}{All worker groups load a ghost-padded field tile in worker-local shared memory. Co-DATA enables shared-memory field staging by default and exposes field staging as a configurable execution step. The default staged loads a ghost-padded blocklet into worker-local shared memory and serves subsequent interpolation requests from the resident tile. Trilinear interpolation reads two neighboring samples along each spatial axis, producing eight field-sample accesses for one interpolation query. A query near a blocklet boundary can therefore require samples owned by an adjacent blocklet. The RK4 integration can also evaluate intermediate positions slightly beyond the resident blocklet before the completed integration step triggers tasklet migration. Co-DATA also supports RK4 integration through a configurable ghost width. An RK4 configuration must select a ghost width sufficient to cover intermediate sampling positions determined by the integration step size, vector-field magnitude, and grid spacing. An RK4 step samples intermediate positions up to $\Delta t \cdot \|\mathbf{v}\|_{\max}$from the current position, and trilinear interpolation requires one additional sample layer. A ghost width of $g \ge \lceil \Delta t \cdot \|\mathbf{v}\|_{\max} / \Delta x \rceil + 1$ therefore covers every RK4 stencil. All evaluated configurations satisfy $\Delta t \cdot \|\mathbf{v}\|_{\max} \le \Delta x$, so we use g = 2 for RK4 and g = 1 for Euler. Any stencil that still extends beyond the resident tile falls back to the global-memory vector field.All worker group threads cooperatively copy disjoint portions of the interior and ghost samples from the global vector-field array before a worker-wide synchronization barrier.}

\subsection{Particle Integration within Blocklets}
\label{sec:locality_particle_computing}

\textcolor{myred}{The computing stage in \Cref{fig:workflow} begins after worker-wide synchronization completes blocklet and tasklet loading. Co-DATA begins particle integration with shared-memory field staging and switches to texture-based integration within the same persistent GPU kernel. During the shared-memory stage, worker group threads advance the staged tasklet batch using the resident shared-memory field data, record the requested trajectory samples, and write updated particle states to global memory. Tasklets crossing blocklet boundaries become associated with destination blocklets, while tasklets reaching termination conditions complete execution. When few unfinished particles remain, repeated blocklet crossings can require field-tile loading and tasklet migration for only a few integration steps per blocklet visit. The texture stage avoids repeated field staging and blocklet migration by assigning each remaining particle to one thread for integration until completion.}

\textbf{Parallel Tasklet Integration.} Parallel tasklet integration advances every tasklet in the loaded batch through the configured numerical integration scheme. Worker threads traverse the tasklet batch with a stride equal to the worker thread count, allowing all CUDA warps in the worker to participate in particle integration. Every participating thread loads one particle state from the global particle-state array into registers and repeatedly applies the configured numerical integration scheme. Trilinear interpolation reads $\widetilde{F}_j$ when shared-memory staging is enabled, and the complete interpolation stencil resides in the staged tile. Every other sampling request reads the global vector-field array. Euler performs one interpolation per integration step, while RK4 performs interpolation at four integration positions. Blocklet-local integration stops when the particle leaves the spatial bounds of $B_j$ or reaches a termination condition.

\textbf{Tasklet Completion and Migration.} Tasklet classification determines the runtime destination of every updated particle state. A tasklet reaching the maximum integration-step count, leaving the global vector-field domain, or producing motion below the velocity threshold completes execution. A tasklet remaining inside the global vector-field domain but crossing the nonoverlapping spatial bounds of the resident blocklet remains unfinished and becomes associated with the blocklet containing the updated particle position. Migration is triggered by the spatial bounds of $B_j$ rather than the outer boundary of the ghost-padded shared-memory tile $\widetilde{F}_j$, because ghost samples provide interpolation support without extending blocklet ownership. The updated position and integration-step index return to the global particle-state array before the worker processes another blocklet. Persistent workers exit after all tasklets complete execution.

Algorithm~\ref{alg:blocklet_processing} describes the logical processing performed after Algorithm~\ref{alg:persistent_kernel} assigns blocklet $B$ and tasklet batch $\mathcal{T}$ to one worker. \textsc{ProcessBlocklet} prepares the field data required by $B$, advances every tasklet in $\mathcal{T}$, completes terminated tasklets, and migrates unfinished tasklets leaving $B$. 
The loading portion of Algorithm~\ref{alg:blocklet_processing} prepares the field data required by the selected blocklet. Line 3 invokes \textsc{LoadFieldBlocklet} before tasklet integration begins. The default CUDA implementation cooperatively stages the blocklet samples and required ghost samples in worker-local shared memory. Supplemental Material, Implementation Details, describes cooperative copying, ghost-sample loading, and worker synchronization.

The computing portion of Algorithm~\ref{alg:blocklet_processing} advances the loaded tasklet batch and determines the destination of every tasklet. Lines 4--7 execute integration steps while a tasklet remains unfinished and the particle position remains inside $B$. Lines 8--14 complete terminated tasklets and invoke \textsc{Migrate} for unfinished tasklets leaving $B$. \textsc{Migrate} associates a tasklet with destination blocklet $B_{\mathrm{dst}}$ and conditionally enqueues $B_{\mathrm{dst}}$ when no pending work item already represents $B_{\mathrm{dst}}$. Supplemental Material, Implementation Details, describes particle-state transfer, interpolation, integration, association-list insertion, and destination-blocklet enqueue operations.

\textcolor{myred}{\textbf{Texture-Based Integration.} During the later stages of particle tracing, remaining particles may repeatedly circulate among blocklets containing flow features that span blocklet boundaries, resembling the ``ping pong effect’’ \cite{wang2025parallelize}. Repeated blocklet visits require tasklet migration and field-tile loading even when only a few unfinished particles remain to reuse the staged samples. To avoid repeated migration and field staging, Co-DATA switches to texture-based integration within the same persistent GPU kernel. Each participating thread loads one unfinished particle's state from the global particle array and advances the particle until completion. Velocity evaluations apply FP32 software interpolation to the eight corner samples obtained through integer-indexed surface reads. Blocklet crossings no longer interrupt integration or trigger migration and enqueue operations. Each thread records the requested trajectory samples and writes the final particle state to the global particle array.}

\subsection{Blocklet Density Rule}

Particle-tracing execution time depends on blocklet size and tasklet spatial concentration.  Blocklet size controls field-loading volume, shared-memory consumption, boundary-crossing frequency, and the number of tasklets capable of reusing one resident field tile. Tasklet spatial concentration controls the amount of field-data reuse available during every blocklet visit. We use ablation experiments to demonstrate how to configure Co-DATA to achieve optimal performance.

\textbf{Blocklet-Size Selection.} Blocklet size balances spatial reuse against loading and migration costs. A narrow blocklet reduces the field data loaded during one worker visit but increases the total number of blocklets and the frequency of tasklet migration. A wide blocklet covers more integration steps but increases the absolute shared-memory allocation of every worker. The shared-memory allocation limits the number of concurrent workers resident on one streaming multiprocessor and therefore controls the available latency-hiding capacity.

As shown in \Cref{tab:blocklet_size_selection}, blocklet size $b=8$ achieves the lowest GPU kernel time across all four datasets by providing the highest effective resident-worker capacity among the evaluated blocklet sizes. Blocklet size $b=4$ requires only 18.5 KiB of shared memory per worker and therefore leaves substantial shared-memory capacity unused. Blocklet size $b=8$ increases the per-worker shared-memory allocation while still allowing three resident workers per streaming multiprocessor. Increasing the blocklet size to $b=16$ raises the total shared-memory allocation to 84.3 KiB per worker but reduces the resident-worker capacity from three workers to one worker per streaming multiprocessor. 

\begin{table}[H]
    \centering
    \caption{Ablation study comparing blocklet size ($b$) for Co-DATA particle tracing to optimize the trade-off between field-data reuse and shared-memory (SMEM) consumption across four vector fields. Initial particle positions are sampled independently and uniformly within $[0.30,\,0.45]\times[0.30,\,0.45]\times[0.10,\,0.15]$ in normalized domain coordinates.}
    \label{tab:blocklet_size_selection}
    \scriptsize
    \begin{tabular*}{\columnwidth}{@{\extracolsep{\fill}}rrrrrr@{}}
        \toprule
        \multirow{2}{*}{$b$} & \multirow{2}{*}{SMEM} & \multicolumn{4}{c}{Time (ms)} \\
        \cmidrule(lr){3-6}
        & & Plume & Half Cyl. & CTBL3D & Tangaroa \\
        \midrule
        2  & 16.8 KiB & 829.75 & 92.73 & 1439.79 & 255.41 \\
        4  & 18.5 KiB & 172.88 & 65.59 & 222.55 & 44.45 \\
        \textbf{8}  & \textbf{27.7 KiB} & \textbf{104.39} & \textbf{60.07} & \textbf{106.25} & \textbf{38.48} \\
        16 & 84.3 KiB & 147.01 & 71.45 & 166.86 & 51.75 \\
        \bottomrule
    \end{tabular*}
\end{table}

\textbf{Initial Blocklet Density Rule.} We use the tasklet density contained in the blocklet to predict the performance of Co-DATA relative to CUDA POP. 
For $N_T$ unfinished tasklets and $N_B^+$ nonempty blocklets, blocklet density is
$
\rho_B = \frac{N_T}{N_B^+}.
\label{eq:blocklet_density}
$

Low blocklet density ($\rho_B < \rho_B^*$, where $\rho_B^*$ is an experimental calibration threshold) indicates insufficient tasklets per blocklet to amortize the overhead of work assignment, synchronization, tasklet-index access, and shared-memory field loading, leading Co-DATA to reject the Co-DATA execution model in favor of the POP baseline. High blocklet density ($\rho_B \geq \rho_B^*$) increases the potential field-data reuse obtained from every resident field tile, making Co-DATA a candidate execution model.

Initial blocklet density remains a necessary reuse indicator rather than a complete description of the initial particle distribution. At equal $N_0$ and $\rho_0$, changing only the spatial allocation of particles across the same nonempty blocklets changes the speedup of Co-DATA over Baseline POP from $2.89\times$ to $5.14\times$ for Euler and from $3.84\times$ to $7.10\times$ for RK4 (See Appendix). Initial density alone therefore does not determine performance, and the calibrated threshold provides an empirical screening rule rather than a universal performance predictor, while \Cref{sec:limitations} discusses the remaining risk for distributions outside the calibration regime.
\section{Evaluation}

In this section, we evaluate the performance of Co-DATA for GPU particle tracing. 

\subsection{Environment}

\textbf{Platforms.} \textcolor{myred}{We evaluate Co-DATA on a consumer laptop platform and a supercomputer platform to examine performance across two NVIDIA GPU architectures. The local platform contains an NVIDIA GeForce RTX 5070 Ti Laptop GPU with 12 GB of GDDR7 memory. The NERSC platform contains an NVIDIA A100 PCIe GPU with 40 GB of HBM2 memory.}

Co-DATA is implemented in C++ and CUDA. GPU kernel time excludes vector-field file loading and host--device setup. We use single-precision vector-field samples and single-precision particle positions, a blocklet width of eight grid points, one ghost-sample layer for Euler integration, two ghost-sample layers for RK4 integration, 256 threads per worker, and a tasklet-batch capacity of 4096. GPU kernel time excludes vector-field file loading, particle initialization, and host--device setup on the evaluated platform. All time statistics are recorded after the GPU warm-up, and reported kernel times use the median to reduce sensitivity to transient timing variation.

\subsection{Performance Analysis}

To evaluate the efficiency of the co-scheduling algorithm in Co-DATA, we conduct a comprehensive series of experiments. Experiments across four vector fields vary particle count, maximum integration-step count, integration step size, and initial particle distribution. GPU kernel time measures device execution cost, and NVIDIA Nsight Compute (NCU) hardware counters measure memory-system behavior.

\textcolor{myred}{\textbf{Baselines approach.} Performance comparisons include Baseline (Global-Memory POP, GM-POP), Baseline (Texture-Memory POP, TM-POP), and Baseline (Viskores). (1) Baseline (GM-POP) assigns one particle to one thread and samples the regular-grid vector field directly from GPU global memory without blocklet-based task grouping or shared-memory staging. (2) Baseline (TM-POP) retains the same particle-per-thread execution, stores the vector field in a three-dimensional CUDA array, and fetches the eight interpolation corners through integer-indexed surface reads on the texture/surface memory path. Surface reads avoid the interpolation-weight quantization of CUDA linear texture filtering, and FP32 software interpolation preserves the numerical operation used by Baseline (GM-POP). (3) Baseline (Viskores) uses the backend of Viskores and executes \texttt{viskores::filter::flow::ParticleAdvection} on a uniform structured-grid dataset \cite{Moreland2026, wang2025parallelize, Schwartz2021}. The Viskores uses Euler or RK4, depending on the integration method evaluated in the comparison.}

\textcolor{myred}{\textbf{Comparable tracing workload.} Every comparison receives the same three-dimensional velocity field and identical ordered initial particle positions. Every compared method uses the same numerical integrator, integration step size, maximum integration-step count, floating-point precision, interpolation convention, boundary handling, and termination criteria within one configuration. The output contains one final position for every input particle, and intermediate trajectory positions are not stored.  Performance tables report the median GPU kernel time of 100 runs, following 20 warm-up runs. Kernel timing excludes vector-field file reading, GPU buffer allocation, CPU--GPU input transfer, and GPU--CPU output transfer. Co-DATA timing includes initial blocklet--tasklet association and MPMC queue population on the GPU, all runtime queue operations, field staging or texture sampling, and particle integration. The regular-grid vector fields allow blocklet geometry to be computed directly from the grid dimensions and fixed blocklet width, eliminating a separate data-dependent blocklet-construction or preprocessing stage. Baseline (Viskores) timing uses CUPTI activity records to sum the durations of GPU kernels launched by \texttt{ParticleAdvection::Execute()}, excluding memory allocation and CPU--GPU transfers performed outside the measured kernels.}

\textcolor{myred}{\textbf{Evaluation Metrics.} We use five GPU metrics to explain the arithmetic utilization and memory-system behavior of the evaluated methods: (1) \textbf{FMA-pipe utilization}reports the percentage of the GPU's peak sustained FP32 FMA throughput and indicates how effectively the kernel uses the GPU floating-point pipelines. (2) \textbf{Effective FP32 throughput} is computed as $\mathrm{FADD}+\mathrm{FMUL}+2\mathrm{FFMA}$ divided by kernel time and quantifies the rate of useful FP32 arithmetic performed by the kernel. (3) \textbf{DRAM traffic} measures the bytes transferred between the L2 cache and device memory and quantifies off-chip data movement. (4) \textbf{Global/local-data request wavefronts} measure batches of requests processed through the L1TEX global/local-data path and expose the on-chip request-processing cost of field loading, particle-state access, and runtime management. (5) \textbf{Shared-memory request wavefronts} measure batches of requests processed through the L1TEX shared-memory path and indicate the extent to which particle integration accesses staged field data.}

\begin{figure}[t]
    \centering
    \includegraphics[width=\columnwidth]{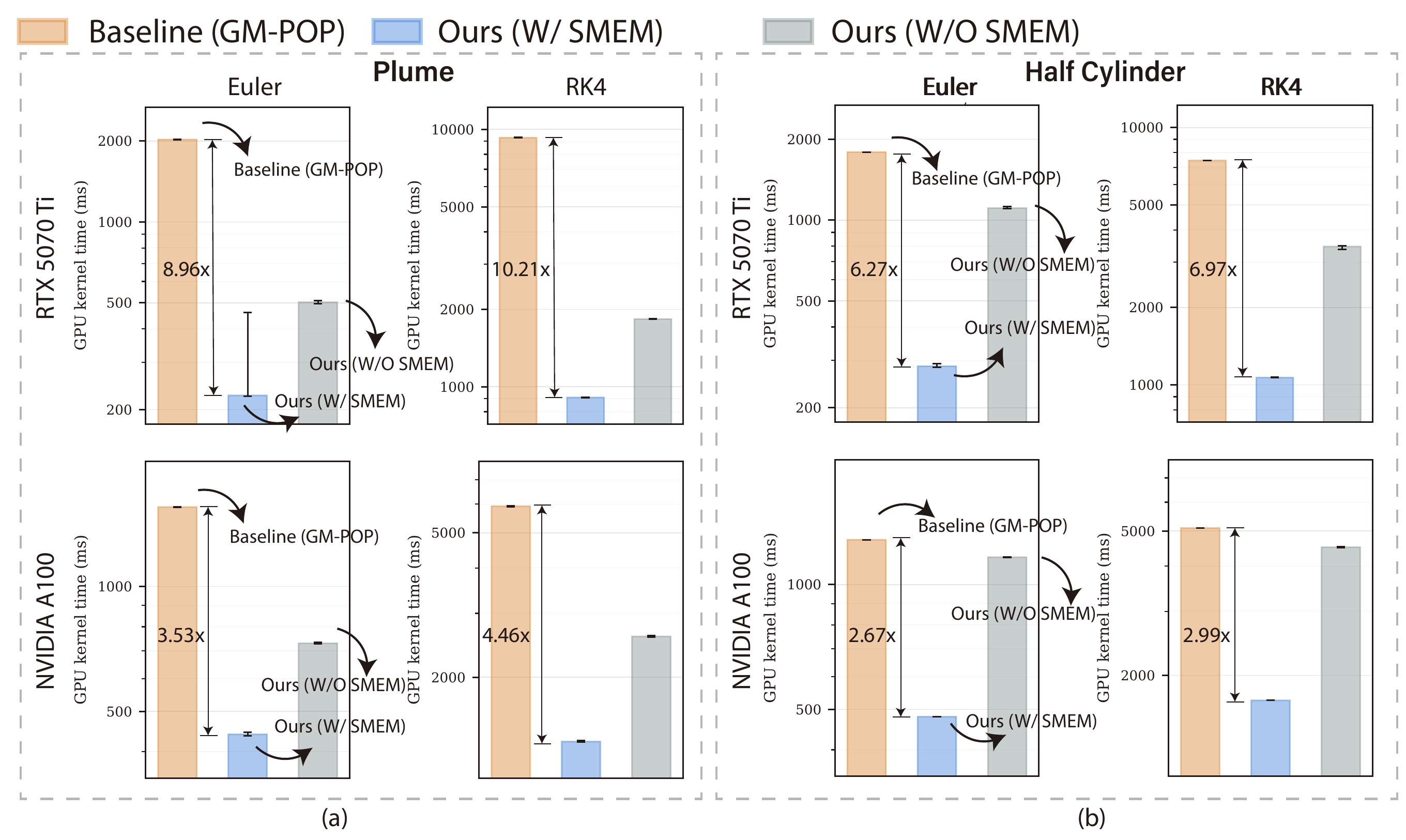}
    \caption{\textcolor{myred}{GPU kernel-time distributions for Baseline POP and Co-DATA with and without cooperative shared-memory staging on (a) Plume and (b) Half Cylinder. Rows report the RTX 5070 Ti Laptop GPU and NVIDIA A100 GPU, while columns report Euler and RK4 integration. }}
    \label{fig:staging_ablation}
\end{figure}

\begin{table}[t]
\centering
\caption{\textcolor{myred}{Median GPU kernel time under increasing particle count for Baseline (GM-POP), Baseline (Viskores), and Ours on Plume and Half Cylinder in RTX 5070Ti. Initial particle positions are sampled independently from a uniform distribution within an axis-aligned box centered at the data domain center.}}
\label{tab:particle_count_results}
\scriptsize
\color{myred}
\setlength{\tabcolsep}{2pt}
\resizebox{\columnwidth}{!}{%
\begin{tabular}{@{}llrrrrrr@{}}
\toprule
Dataset & $N$ & \multicolumn{3}{c}{Euler} & \multicolumn{3}{c}{RK4} \\
\cmidrule(lr){3-5}\cmidrule(lr){6-8}
& & Baseline POP & Viskores & Co-DATA & Baseline POP & Viskores & Co-DATA \\
\midrule
\multirow{10}{*}{Plume}
& 100  & 5.2    & 48.2   & \textbf{3.1}   & 18.6   & 203.8   & \textbf{8.9} \\
& 1K   & \textbf{8.5} & 53.0   & 10.7  & 35.7   & 212.5   & \textbf{30.8} \\
& 5K   & \textbf{8.6} & 54.2   & 17.9  & \textbf{35.9} & 203.1 & 50.9 \\
& 20K  & 25.2   & 148.0  & \textbf{23.1} & 119.0  & 524.0   & \textbf{66.4} \\
& 35K  & 58.97 & 246.7 & \textbf{24.4}  & 255.1  & 849.3   & \textbf{73.2} \\
& 50K  & 90.5   & 368.2  & \textbf{30.2} & 383.9  & 1352.2  & \textbf{79.7} \\
& 80K  & 143.3  & 570.3  & \textbf{36.0} & 691.0  & 2114.5  & \textbf{98.9} \\
& 100K & 184.3  & 714.0  & \textbf{45.3} & 847.3  & 2638.7  & \textbf{113.8} \\
& 500K & 1027.0 & 3519.2 & \textbf{126.5} & 4285.2 & 13114.7 & \textbf{454.6} \\
& 1M   & 2027.2 & 7376.9 & \textbf{226.1} & 9288.8 & 26121.5 & \textbf{908.9} \\
\midrule
\multirow{10}{*}{Half Cyl.}
& 100  & 4.1    & 48.4   & \textbf{2.5}   & 15.5   & 200.9   & \textbf{7.1} \\
& 1K   & \textbf{8.6} & 53.4   & 14.8  & \textbf{35.7} & 209.2 & 42.6 \\
& 5K   & \textbf{8.7} & 54.2   & 21.1  & \textbf{36.2} & 214.4 & 97.2 \\
& 20K  & \textbf{26.3} & 147.0 & 33.5 & \textbf{122.1} & 550.2 & 150.2 \\
& 35K  & 50.8 & 248.4 & \textbf{48.5} & 266.2  & 894.4   & \textbf{170.3} \\
& 50K  & 80.6   & 368.2  & \textbf{61.7} & 391.2  & 1414.0  & \textbf{183.6} \\
& 80K  & 126.4  & 574.6  & \textbf{70.2} & 672.4  & 2080.5  & \textbf{202.5} \\
& 100K & 157.1  & 719.1  & \textbf{83.5} & 836.8  & 2631.6  & \textbf{217.3} \\
& 500K & 821.4  & 3574.3 & \textbf{150.3} & 4234.2 & 12794.8 & \textbf{569.6} \\
& 1M   & 1791.2 & 7299.8 & \textbf{285.5} & 7442.3 & 26171.8 & \textbf{1068.1} \\
\bottomrule
\end{tabular}%
}
\end{table}

\begin{observation}
\textbf{Observation 1.}
Co-DATA achieves up to 10.22$\times$ and 32.63$\times$ speedups over naive global-memory POP (GM-POP) and Viskores, respectively, and 1.04$\times$--1.56$\times$ over TM-SB, the strongest baseline. Shared-memory staging adds up to 3.88$\times$ speedup, while peak-sustained FMA-pipe activity increases from 2.09\% for GM-POP to 28.30\%.
\end{observation}

\textbf{Particle-Count Experiment.} The particle-count experiment evaluates the amount of concurrent tasklet work required to amortize Co-DATA scheduling and field-staging costs. Every configuration uses a maximum integration-step count of 10,000 and varies the particle count from 100 to one million on different datasets. Co-DATA, CUDA POP, and Viskores receive identical seed positions and integration parameters at every particle count. 

\textcolor{myred}{As shown in \Cref{tab:particle_count_results}, Co-DATA provides a consistent advantage over GM-POP for both integrators and both datasets from 35K particles onward. Configurations containing 1K to 20K particles expose cases where scheduling and field-staging costs exceed the available reuse. At one million particles, Co-DATA reaches speedups of 8.97$\times$ and 10.22$\times$ on Plume for Euler and RK4, respectively, and 6.27$\times$ and 6.97$\times$ on Half Cylinder. \Cref{tab:particle_count_results} reports lower Co-DATA kernel time than Viskores for every evaluated configuration and a maximum speedup of 32.63$\times$.}

\textcolor{myred}{\textbf{Shared-Memory Staging Ablation.} The shared-memory staging ablation isolates the performance contribution of cooperatively staging blocklet field samples. Baseline POP, Co-DATA without staging, and Co-DATA with staging trace one million particles for at most 10,000 integration steps on Plume and Half Cylinder.  As shown in \Cref{fig:staging_ablation}, shared-memory staging reduces Co-DATA kernel time in all eight dataset--integrator--GPU configurations. The reduction relative to Co-DATA without staging ranges from 1.66$\times$ for Plume Euler on the A100 to 3.88$\times$ for Half Cylinder Euler on the RTX 5070 Ti. Co-DATA with staging also outperforms Baseline POP in every configuration, reaching 10.21$\times$ on Plume RK4 with the RTX 5070 Ti and 4.46$\times$ on Plume RK4 with the A100.}

\begin{figure}[t]
    \centering
    \includegraphics[width=\columnwidth]{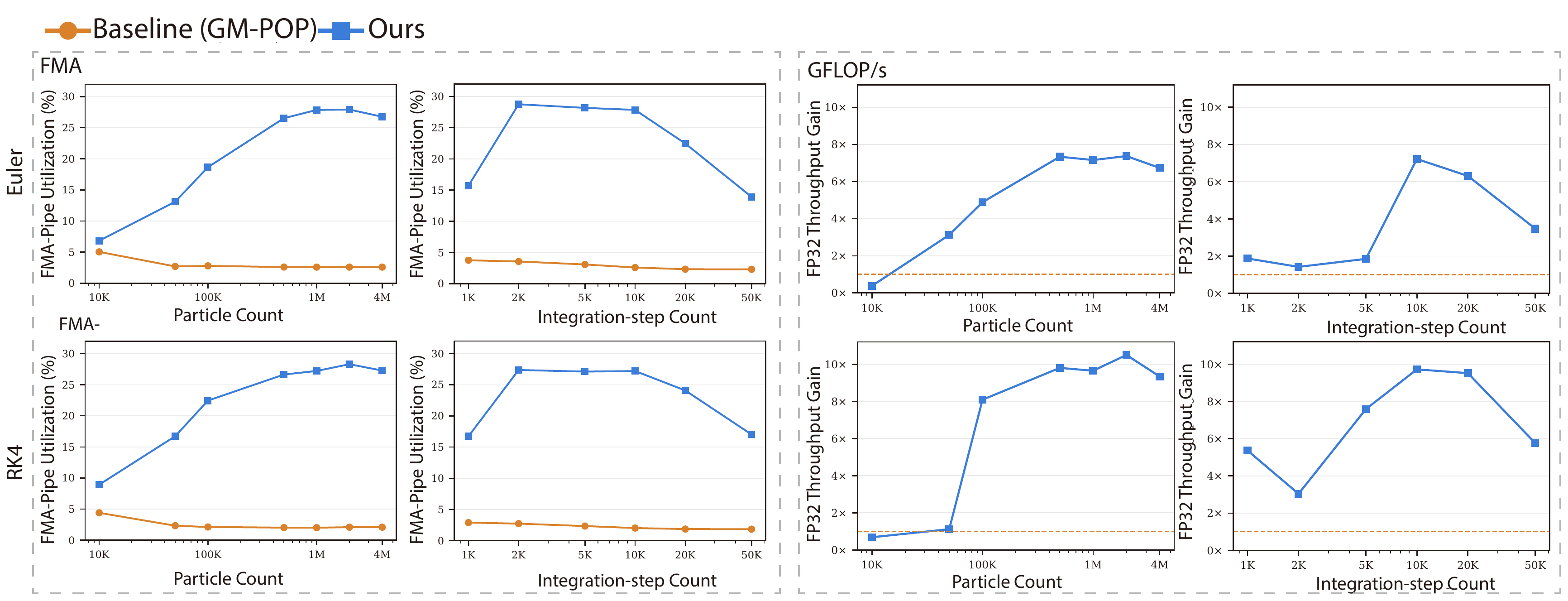}
    \caption{\textcolor{myred}{FMA-pipe utilization and effective FP32 throughput gain over Baseline on Plume under increasing particle count and maximum integration-step count. The top and bottom rows report Euler and RK4, respectively. Columns report particle-count FMA utilization, integration-step-count FMA utilization, particle-count throughput gain, and integration-step-count throughput gain.}}
    \label{fig:fp32_scaling}
\end{figure}

\textcolor{myred}{\textbf{Effective Floating-Point Throughput.} The floating-point throughput experiment measures GPU arithmetic utilization under increasing particle count and maximum integration-step count. The particle-count sweep fixes the maximum integration-step count at 10,000, while the integration-step-count sweep fixes the particle count at one million. FMA-pipe utilization and effective FP32 throughput are reported using  NCU measurements.}

\textcolor{myred}{Co-DATA increases GPU arithmetic utilization when the workload provides sufficient particle-integration work. As shown in
\Cref{fig:fp32_scaling}, Baseline POP reaches 1.84\%--5.04\% of the sustained FMA-pipe peak, while Co-DATA reaches up to 28.30\% in the stable high-workload configurations. With at least 500,000 particles and 10,000 maximum integration steps, Co-DATA achieves 6.73$\times$--7.37$\times$
the effective FP32 throughput of POP for Euler integration and
9.34$\times$--10.50$\times$ for RK4 integration. Co-DATA reaches only 0.38$\times$ and 0.68$\times$ the POP throughput with 10,000 particles under Euler and RK4, respectively, because the workload provides insufficient particle work for amortizing scheduling and field-staging costs.}

\begin{observation}
\textbf{Observation 2.}
Our Co-DATA method reduces normalized particle-integration cost across distributions ranging from an even particle allocation to strong particle concentration, with the largest advantage under the most concentrated distribution.
\end{observation}

\textbf{Particle-Distribution Experiment.} The particle-distribution experiment evaluates Co-DATA under different particle allocations. Every configuration traces one million particles for at most 10,000 steps on Plume with $dt=0.05$. The local configurations use 64 adjacent blocklets near the domain center: uniform distributes particles evenly, skewed places over 90\% in one blocklet, and multimodal places over 90\% in 10\% of the blocklets. The entire-domain configuration distributes particles uniformly across all blocklets. Baseline POP and Co-DATA use identical seeds and termination conditions and execute the same particle-step count.

\textcolor{myred}{
As shown in \Cref{tab:particle_distribution_results}, Co-DATA reduces normalized particle-integration cost under every distribution, with the largest reduction under the skewed distribution. For local-domain RK4, Co-DATA reduces the cost from 0.57 to 0.15 ns/step under the uniform distribution, from 0.86 to 0.12 ns/step under the skewed distribution, and from 0.66 to 0.13 ns/step under the multimodal distribution, corresponding to speedups of 3.84$\times$, 7.10$\times$, and 4.93$\times$, respectively. For entire-domain RK4, the cost decreases from 0.79 to 0.31 ns/step, providing a 2.56$\times$ speedup. Under Euler integration, Co-DATA achieves local-domain speedups of 2.89$\times$, 5.14$\times$, and 4.20$\times$ and an entire-domain speedup of 2.15$\times$.
}

\begin{figure}[!htb]
    \centering
    \includegraphics[width=\columnwidth]{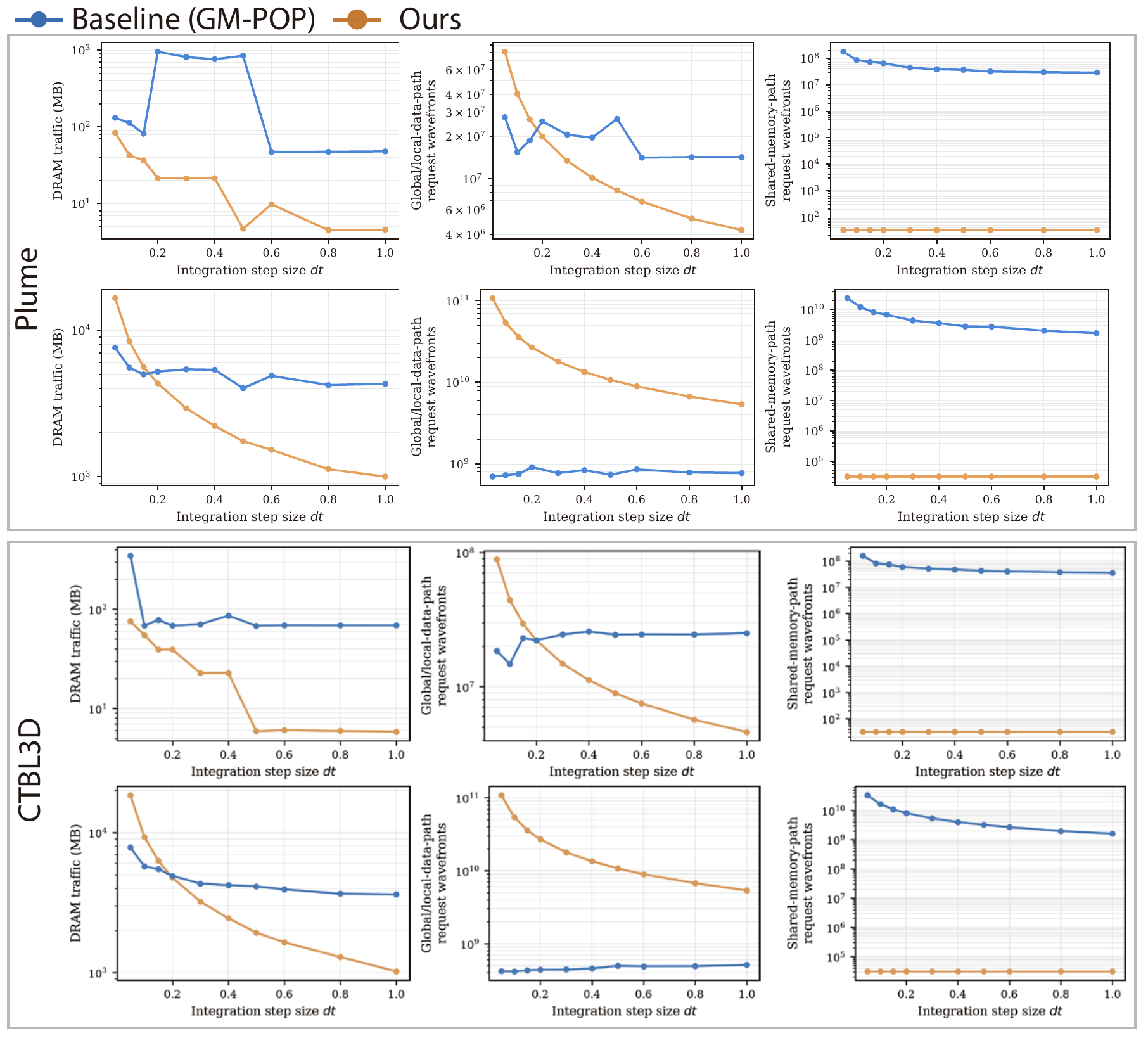}
    \caption{Memory-system behavior across integration step sizes on Plume and Cloud-topped Boundary Layer (CTBL3D). The two rows for each vector field report 1K and 1M particles, respectively. Columns report DRAM traffic, L1TEX request wavefronts through the global/local-data path, and L1TEX request wavefronts through the shared-memory path.}
    \label{fig:ncu_memory_results}
\end{figure}

\begin{observation}
\textbf{Observation 3.}
Co-DATA serves repeated vector-field accesses through shared memory, increases L1TEX shared-memory traffic, and reduces DRAM traffic when sufficient particle-integration work amortizes staging and task-management costs.
\end{observation}

\textbf{Memory-Traffic Experiment.} To evaluate how Co-DATA's shared-memory field reuse changes off-chip DRAM traffic and on-chip memory-path activity, we conduct a memory-traffic experiment. We use NVIDIA Nsight Compute to measure three memory-system metrics on Plume and CTBL3D with 1K and 1M particles while varying the integration step size $dt$.

As shown in \Cref{fig:ncu_memory_results}, for Plume, Co-DATA trades additional blocklet-staging traffic for substantially more shared-memory activity, and sufficient particle-integration work determines whether the tradeoff reduces DRAM traffic. With 1K particles, Co-DATA generates more DRAM traffic than CUDA POP across the tested step sizes, including approximately 50--900 MB for Co-DATA compared with approximately 5--80 MB for CUDA POP. The 1K configuration therefore does not provide enough concurrent particle work to amortize the blocklet-staging traffic. With 1M particles, Co-DATA reduces DRAM traffic at the smaller step sizes, where each particle requires more integration work, but the advantage disappears as $dt$ increases and the integration workload decreases. The L1TEX counters expose the corresponding memory-path shift: Co-DATA generates orders of magnitude more shared-memory request wavefronts than CUDA POP, while Co-DATA substantially reduces global/local-data request wavefronts for the 1M-particle configuration. The Plume measurements therefore show that Co-DATA replaces repeated global-memory accesses with shared-memory accesses only when sufficient particle-integration work amortizes the initial field-staging cost.

\begin{table}[t]
\centering
\caption{Particle-distribution performance on Plume.
Time reports median GPU kernel time in milliseconds over 100 runs.
Steps reports the total executed particle-integration steps,
and ns/step reports normalized execution cost.
Baseline (GM-POP) and Ours execute the same number of
particle-integration steps within every configuration.}
\label{tab:particle_distribution_results}
\scriptsize
\setlength{\tabcolsep}{1.5pt}
\begin{tabular*}{\columnwidth}{@{\extracolsep{\fill}}llllrrrr@{}}
\toprule
\multirow{2}{*}{Method} &
\multirow{2}{*}{Domain} &
\multirow{2}{*}{Distribution} &
\multirow{2}{*}{Steps (M)} &
\multicolumn{2}{c}{Time (ms)} &
\multicolumn{2}{c}{ns/step} \\
\cmidrule(lr){5-6}
\cmidrule(lr){7-8}
& & & & POP & Ours& POP & Ours\\
\midrule
\multirow{4}{*}{Euler}
& \multirow{3}{*}{Local}
& Uniform
& 9909 & 1393.9 & \textbf{481.9}
& 0.1407 & \textbf{0.0486} \\
& & Skewed
& 9668 & 1930.2 & \textbf{375.6}
& 0.1996 & \textbf{0.0388} \\
& & Multimodal
& 9789 & 1499.9 & \textbf{357.5}
& 0.1532 & \textbf{0.0365} \\
\cmidrule(lr){2-8}
& Entire
& Uniform
& 9358 & 1721.2 & \textbf{800.2}
& 0.1839 & \textbf{0.0855} \\
\midrule
\multirow{4}{*}{RK4}
& \multirow{3}{*}{Local}
& Uniform
& 9907 & 5646.7 & \textbf{1470.7}
& 0.5700 & \textbf{0.1485} \\
& & Skewed
& 9635 & 8262.1 & \textbf{1163.4}
& 0.8575 & \textbf{0.1207} \\
& & Multimodal
& 9783 & 6425.7 & \textbf{1304.2}
& 0.6568 & \textbf{0.1333} \\
\cmidrule(lr){2-8}
& Entire
& Uniform
& 9356 & 7416.7 & \textbf{2894.0}
& 0.7927 & \textbf{0.3093} \\
\bottomrule
\end{tabular*}
\end{table}

As shown in \Cref{fig:ncu_memory_results}, for CTBL3D, Co-DATA exhibits the same workload-dependent tradeoff between blocklet staging and shared-memory reuse. With 1K particles, Co-DATA generally produces more DRAM traffic than baseline because the limited particle workload does not amortize the staging cost. With 1M particles, Co-DATA reduces DRAM traffic at the smaller step sizes, including the configurations with the largest integration workloads, but baseline transfers less DRAM data as $dt$ increases and the number of integration steps decreases. Co-DATA reduces L1TEX global/local-data request wavefronts by more than an order of magnitude for the 1M-particle configuration while generating several orders of magnitude more shared-memory request wavefronts than baseline. The shared-memory request count decreases with increasing $dt$ because fewer integration steps generate fewer repeated accesses to staged vector-field values.

\section{Particle-Tracing Case Studies}
\label{sec:case_studies}

The key advantage of Co-DATA is the ability to support particle-based flow analysis through coordinated execution of evolving particle tasks and spatially partitioned vector-field data.  In this section, we demonstrate how Co-DATA satisfies different requirements through several case studies. Three case studies examine flow-structure exploration, particle-transport analysis, and finite-time deformation analysis (See Appendix).

\subsection{Streamline Visualization}

\textbf{Analysis Requirement.} Streamline exploration identifies dominant transport directions, recirculation regions, and local changes in flow orientation within a steady vector field. Plume requires identification of jet expansion after downstream transport. Tangaroa requires identification of flow deflection and recirculation around an immersed geometry. CTBL requires identification of three-dimensional turbulent motion distributed throughout the atmospheric domain.

\textbf{Co-DATA Execution.} Co-DATA generates complete streamlines by advancing tasklets from prescribed seed positions through blocklet-local integration. We seeded 2K particles for Plume and Tangaroa and 4K particles for CTBL, which require 38.64~ms, 55.86~ms, and 105.69~ms of GPU kernel time, respectively. Every tasklet follows the local velocity direction until reaching the integration-step limit, leaving the vector-field domain, or satisfying another termination condition. A tasklet crossing a blocklet boundary becomes associated with the destination blocklet, allowing a worker group to continue the same streamline from newly staged field data.

\begin{figure}[!htb]
    \centering
    \includegraphics[width=\linewidth]{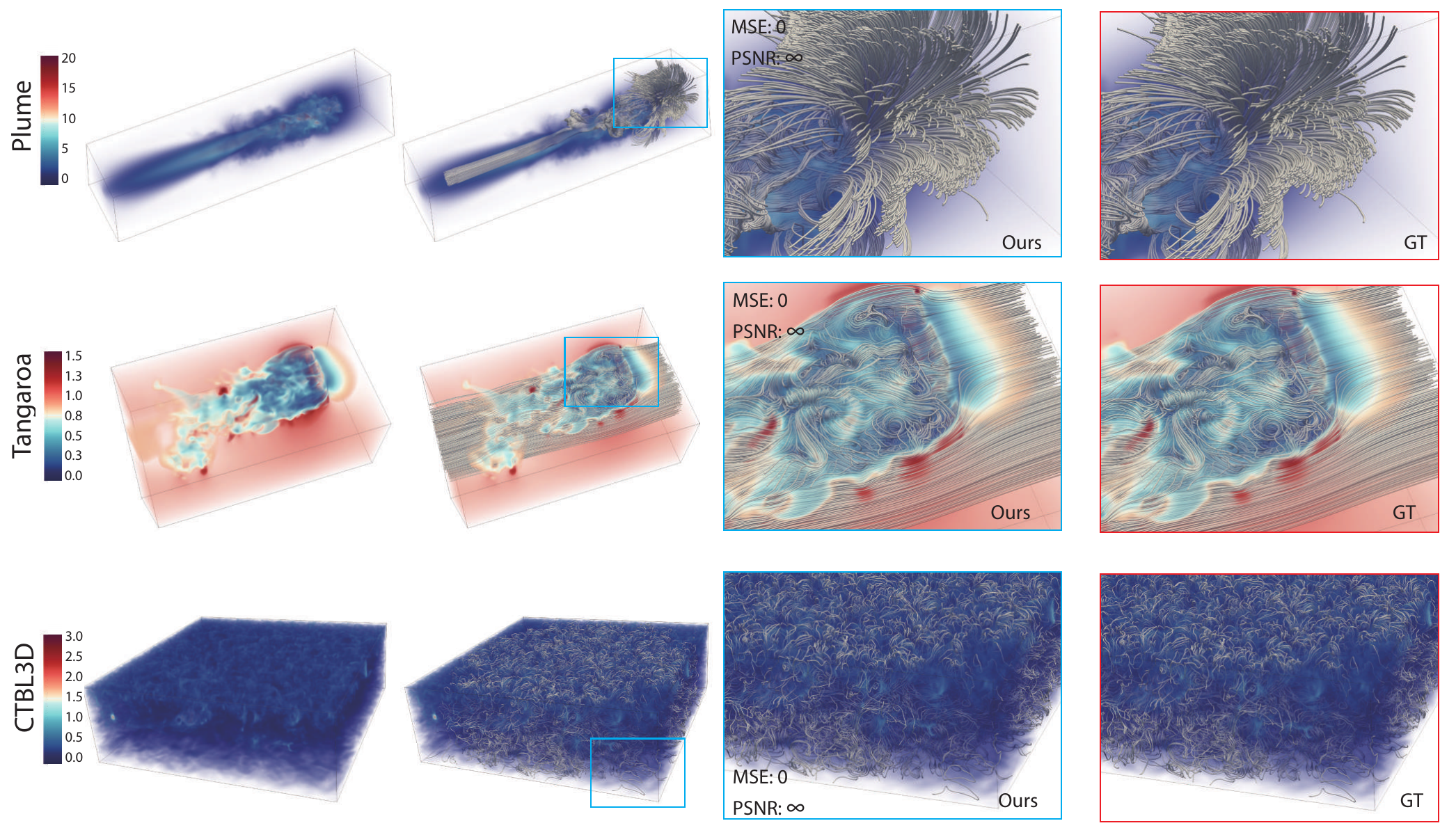}
    \caption{Streamline visualization results generated from three vector fields. The left column shows the vector-field data's volume rendering result, the center column overlays the computed streamlines, and the right column enlarges a representative flow region.}
    \label{fig:streamline}
\end{figure}

\textbf{Analysis Result.} The streamline results in \Cref{fig:streamline} distinguish the characteristic flow structures of all three datasets. Plume contains a narrow upstream trajectory bundle followed by rapid downstream expansion and strongly curved trajectories. Tangaroa contains trajectories deflected around the immersed geometry and recirculating trajectories inside the wake region. CTBL contains densely distributed trajectories with frequent changes in direction across the three-dimensional domain.

\subsection{Particle-Transport Analysis}

\textbf{Analysis Requirement.} Particle-transport analysis determines how a prescribed seed distribution moves through a vector field over a selected integration interval. Initial and final particle distributions reveal transport direction, transport distance, spatial concentration, and dispersion. The three selected datasets represent directed transport, obstacle-mediated redistribution, and turbulent dispersion.

\textbf{Co-DATA Execution.} Co-DATA records the initial and final states of every tasklet while preserving the association between both states. Blocklet-local integration advances a tasklet through every visited blocklet without changing the particle identifier. The persistent particle identifier connects the final state with the corresponding seed after all blocklet migrations complete. For the choice of dt, we choose the dt=0.1 configuration. As shown by \Cref{fig:ncu_memory_results}, the traffic of DRAM at this time is low.

\begin{figure}[!htb]
    \centering
    \includegraphics[width=\linewidth]{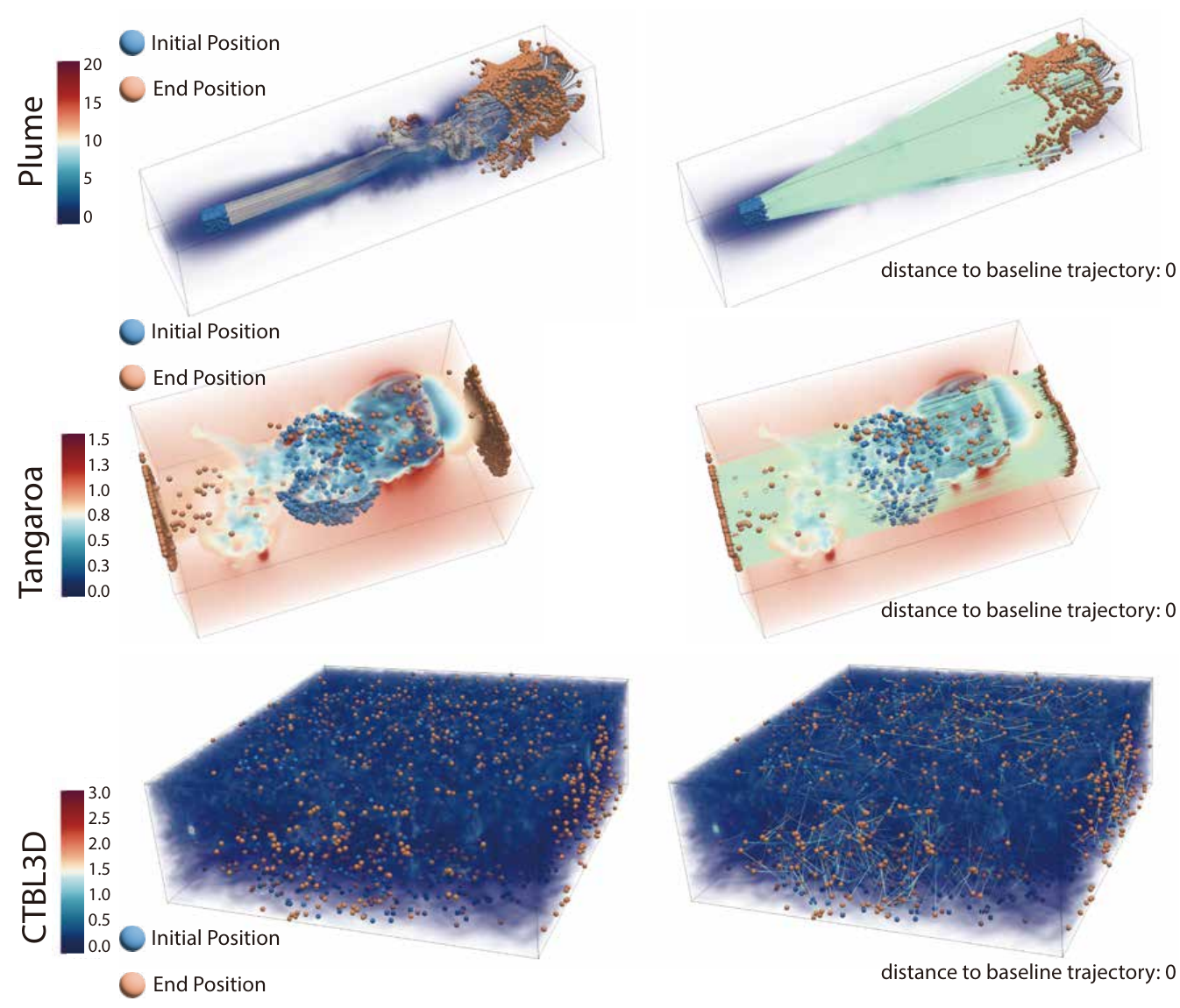}
    \caption{Particle displacement from prescribed seed positions to computed trajectory endpoints for three datasets. Blue spheres denote initial particle positions, and orange spheres denote final particle positions. The left column shows the initial and final particle distributions, while the right column connects corresponding positions with displacement segments.}
    \label{fig:endPts}
\end{figure}

\textbf{Analysis Result.} The endpoint distributions in \Cref{fig:endPts} reveal three distinct transport regimes. Plume moves a compact upstream seed set into an expanded downstream region. Tangaroa redistributes particles around the immersed geometry and across the wake. Cloud-topped Boundary Layer disperses particles throughout the domain without a single dominant transport direction.

\section{Limitations and Discussion}
\label{sec:limitations}

The measured performance is limited by particle workload, initial-density selection, and the evaluated field representations. Particle counts and trajectories determine the work available to reuse a staged blocklet. A density threshold measures only the initial average particle count per nonempty blocklet. 

Co-DATA does not outperform Baseline POP for every evaluated workload below 35K particles. On Plume, Co-DATA is slower under Euler integration at 1K and 5K particles and under RK4 integration at 5K particles. On Half Cylinder, Co-DATA is slower under both integration methods at 1K, 5K, and 20K particles.

The initial-density rule cannot guarantee acceleration outside the calibration regime because average density does not determine particle allocation or subsequent motion. Equal particle counts and equal numbers of nonempty blocklets can represent different particle allocations. Particle migration can change blocklet populations after the initialization decision.

Shared-memory staging and batch capacity require configuration-specific evaluation. Tile width changes the field-loading volume and the locations where particles leave a blocklet. Batch capacity changes both the number of particle identifiers collected per visit and the shared-memory allocation. 

Unstructured and time-varying fields remain outside the evaluated method. Unstructured meshes require cell-location structures and irregular interpolation neighborhoods, while time-varying fields require temporal interpolation and field-snapshot management.
\section{Conclusion and Future Work}

Co-DATA reduces particle-tracing kernel time through blocklet-based task grouping and persistent CUDA thread-block execution. Across particle-count workloads, Co-DATA achieves a maximum speedup of $10.22\times$ over the naive global-memory POP baseline (GM-POP) and increases peak-sustained FMA-pipe activity from 2.09\% to 28.30\%.

Future extensions require mesh-dependent field access, temporal interpolation, and distributed particle routing. Unstructured meshes would replace regular-grid blocklet lookup with cell-location structures. Time-varying fields would add field-snapshot access and interpolation in time. Multi-GPU execution would assign field ownership and transfer particles between devices after partition crossings.

\acknowledgments{%
	This work was supported by the Scientific Discovery through Advanced Computing \(SciDAC\) program funded by U.S. Department of Energy, Office of Science, Advanced Scientific Computing Research
}

\bibliographystyle{abbrv-doi-hyperref-narrow}

\bibliography{Reference}

\appendix 
\crefalias{section}{appendix} 
\clearpage

\textbf{Appendix of Co-DATA: Co-scheduling Data and Tasks for Locality-Aware Particle Tracing on GPUs}

\section{DETAILS OF THE DATASETS}

\textbf{Datasets.} We evaluate Co-DATA using multiple three-dimensional regular-grid vector fields spanning buoyancy-driven flow, bluff-body flow, atmospheric boundary-layer turbulence, ocean flow, and an analytical synthetic benchmark. Dataset storage ranges from 77.76 MB to 2.7 GB. Every dataset stores three single-precision velocity components per grid point, providing different spatial dimensions, flow structures, and working-set sizes for evaluating particle-tracing performance. \Cref{table:datasets} reports detailed dataset dimensions, sources, and storage sizes.

\begin{table}[htbp]
  \centering
  \caption{Three-dimensional regular-grid vector fields used for particle-tracing evaluation. Resolution reports the number of grid points along the $x$, $y$, and $z$ axes. Data type specifies the precision of the vector field samples. Size reports the three-component single-precision vector-field storage without particle states or auxiliary indexing structures.}
  \label{table:datasets}
  \scriptsize
  \color{myred}
  \resizebox{\columnwidth}{!}{%
  \begin{tabular}{llll}
    \toprule
    Dataset & Resolution & Data Type & Size \\
    \midrule
    Plume & $126 \! \times \! 126 \! \times \! 512$ & float32 & 97.54 MB \\
    Half Cylinder \cite{BaezaRojo19SciVisa} & $640 \! \times \! 240 \! \times \! 80$ & float32 & 147.46 MB \\
    Cloud-topped Boundary Layer \cite{greenwald2018uncertainty} & $384 \! \times \! 384 \! \times \! 130$ & float32 & 230.03 MB \\
    Tangaroa \cite{gerrisflowsolver} & $300 \! \times \! 180 \! \times \! 120$ & float32 & 77.76 MB \\
    Nyx \cite{SDRBenchWebsite, zhao2020sdrbench, almgren2013nyx} & $512 \! \times \! 512 \! \times \! 512$ & float32 & 2.7 GB \\
  \bottomrule
  \end{tabular}%
  }
\end{table}

\section{Additional Experiments Based on the RTX 5070 Ti and NVIDIA A100}
\label{sec:5070ti}

\textbf{Initial Blocklet Density Rule Experiment.} The blocklet density experiment evaluates whether initial blocklet density can accurately identify the execution regime in which Co-DATA outperforms CUDA POP. We evaluate CTBL and Tangaroa using multiple particle-count and initial blocklet density configurations that span a wide range of initial blocklet densities. For every configuration, we compute the initial blocklet density as $\rho_B=N/N_B^{+}$, where $N$ denotes the initial particle count and $N_B^{+}$ denotes the number of initially nonempty blocklets. Co-DATA, CUDA POP, and Viskores use identical seeds, integration parameters, and a maximum integration-step count of 10K.

\begin{figure}[t]
    \centering
    \includegraphics[width=\columnwidth]{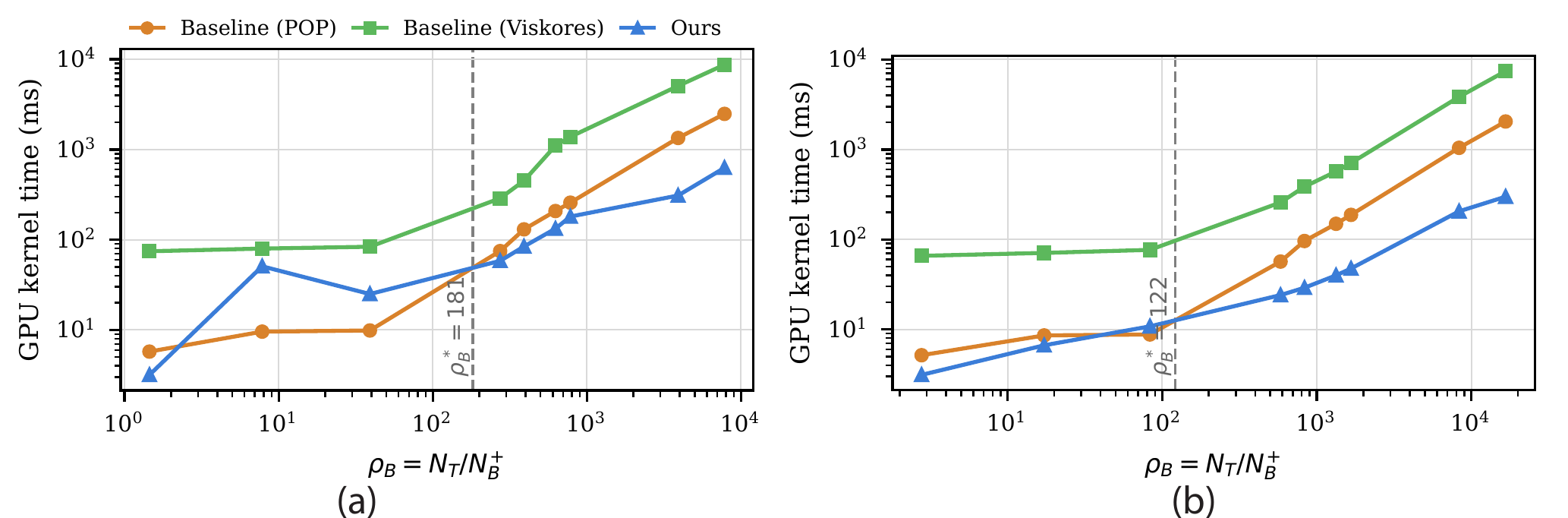}
    \caption{GPU kernel time versus initial blocklet density for different datasets. (a) Cloud-topped Boundary Layer and (b) Tangaroa. The gray dashed line marks the empirical switching threshold $\rho_B^{*}$, defined as the final intersection between Baseline (GM-POP) and Co-DATA. }
    \label{fig:appendix_rho_particle_count}
\end{figure}

As shown in \Cref{fig:appendix_rho_particle_count}, the measured crossover occurs at $\rho_B^{*}=181$ for Cloud-topped Boundary Layer and $\rho_B^{*}=122$ for Tangaroa. Below each threshold, CUDA POP is generally faster because the available particle work per initially nonempty blocklet is insufficient to amortize Co-DATA scheduling and blocklet-staging costs. Above each threshold, Co-DATA remains faster than CUDA POP for every evaluated higher-density configuration. The performance gap also increases with blocklet density: at the highest tested densities, Co-DATA requires several hundred milliseconds, whereas CUDA POP requires several thousand milliseconds on both datasets. Viskores remains slower than both GPU implementations across the evaluated density range.

\textbf{Tasklet-Batch Capacity Ablation.}
The tasklet-batch capacity ablation evaluates how the number of tasklets processed during each blocklet visit affects Co-DATA performance. The tasklet-batch capacity $M$ specifies the maximum number of tasklet identifiers collected during one blocklet visit and therefore controls both the amount of work processed per batch and the worker-local shared-memory allocation. A smaller $M$ limits the amount of particle work processed per batch, whereas a larger $M$ increases the shared-memory footprint of each worker group. We sweep $M$ from 1024 to 16384 with $dt=0.05$ on Plume using maximum integration-step counts of 10K and 3K. For each workload, \Cref{tab:tasklet_batch_ablation} reports relative performance as $T_{1024}/T_M$, where a value greater than one indicates a reduction in execution time relative to $M=1024$.
\begin{table}[t]
\centering
\caption{Ablation study for different tasklet batches. For every workload and batch capacity $M$, the relative performance is $T_{1024}/T_M$ .}
\label{tab:tasklet_batch_ablation}
\scriptsize
\setlength{\tabcolsep}{5pt}
\begin{tabular*}{\columnwidth}{@{\extracolsep{\fill}}rrr@{}}
\toprule
Tasklet-batch capacity & 10K steps & 3K steps \\
\midrule
1024  & 1.000$\times$ & 1.000$\times$ \\
2048  & 2.182$\times$ & 2.125$\times$ \\
4096  & \textbf{2.765$\times$} & \textbf{2.750$\times$} \\
8192  & 1.260$\times$ & 1.119$\times$ \\
12288 & 0.973$\times$ & 1.026$\times$ \\
16384 & 1.127$\times$ & 0.938$\times$ \\
\bottomrule
\end{tabular*}
\end{table}
As shown in \Cref{tab:tasklet_batch_ablation}, a tasklet-batch capacity of 4096 provides the highest relative performance for both integration workloads. Increasing $M$ from 1024 to 4096 improves relative performance from 1.000$\times$ to 2.765$\times$ for the 10K-step workload and from 1.000$\times$ to 2.750$\times$ for the 3K-step workload. Increasing $M$ beyond 4096 reduces performance: $M=8192$ achieves only 1.260$\times$ and 1.119$\times$, while $M=12288$ and $M=16384$ provide little or no improvement over $M=1024$ for at least one workload. The consistent optimum at $M=4096$ across both integration limits motivates the use of 4096 as the default tasklet-batch capacity in the remaining experiments.

\textcolor{myred}{\textbf{Spatial-Binning and Texture Ablation.}
The ablation separates the performance contributions of spatial task grouping, texture-based field access, and persistent device-side scheduling. Baseline POP assigns one particle to one CUDA thread and reads interpolation samples through direct global-memory access, while texture-based POP retains the same particle-per-thread execution and reads interpolation samples through the texture path. Iterative spatial binning counts particles in every blocklet, compacts the nonempty blocklets, computes blocklet offsets through a prefix sum, reconstructs a blocklet-contiguous particle-identifier array, and launches a separate blocklet-processing kernel during every regrouping round. Texture-based spatial binning retains the same reconstruction and kernel-launch operations and replaces shared-memory field sampling with texture-based field sampling. Co-DATA maintains blocklet--tasklet associations and schedules active blocklets through a device-side queue without reconstructing a globally blocklet-contiguous particle array.
}

\textcolor{myred}{As shown in \Cref{tab:appendix_spatial_binning}, Co-DATA achieves the lowest GPU kernel time for all six dataset--integrator workloads. For Euler integration, Co-DATA requires 279.3, 323.1, and 363.9~ms on Half Cylinder, CTBL, and Tangaroa, respectively, compared with 290.2, 365.5, and 569.2~ms for texture-based spatial binning. For RK4 integration, Co-DATA requires 1040.5, 1196.0, and 1340.8~ms, compared with 1083.7, 1296.7, and 1925.9~ms for texture-based spatial binning. Texture-based access reduces the POP execution time on every evaluated workload. Similarly, texture-based spatial binning reduces the execution time relative to spatial binning, from 368.6--614.0~ms to 290.2--569.2~ms under Euler integration and from 1434.8--2110.5~ms to 1083.7--1925.9~ms under RK4 integration.}

\begin{figure}[t]
    \centering
    \includegraphics[width=\columnwidth]{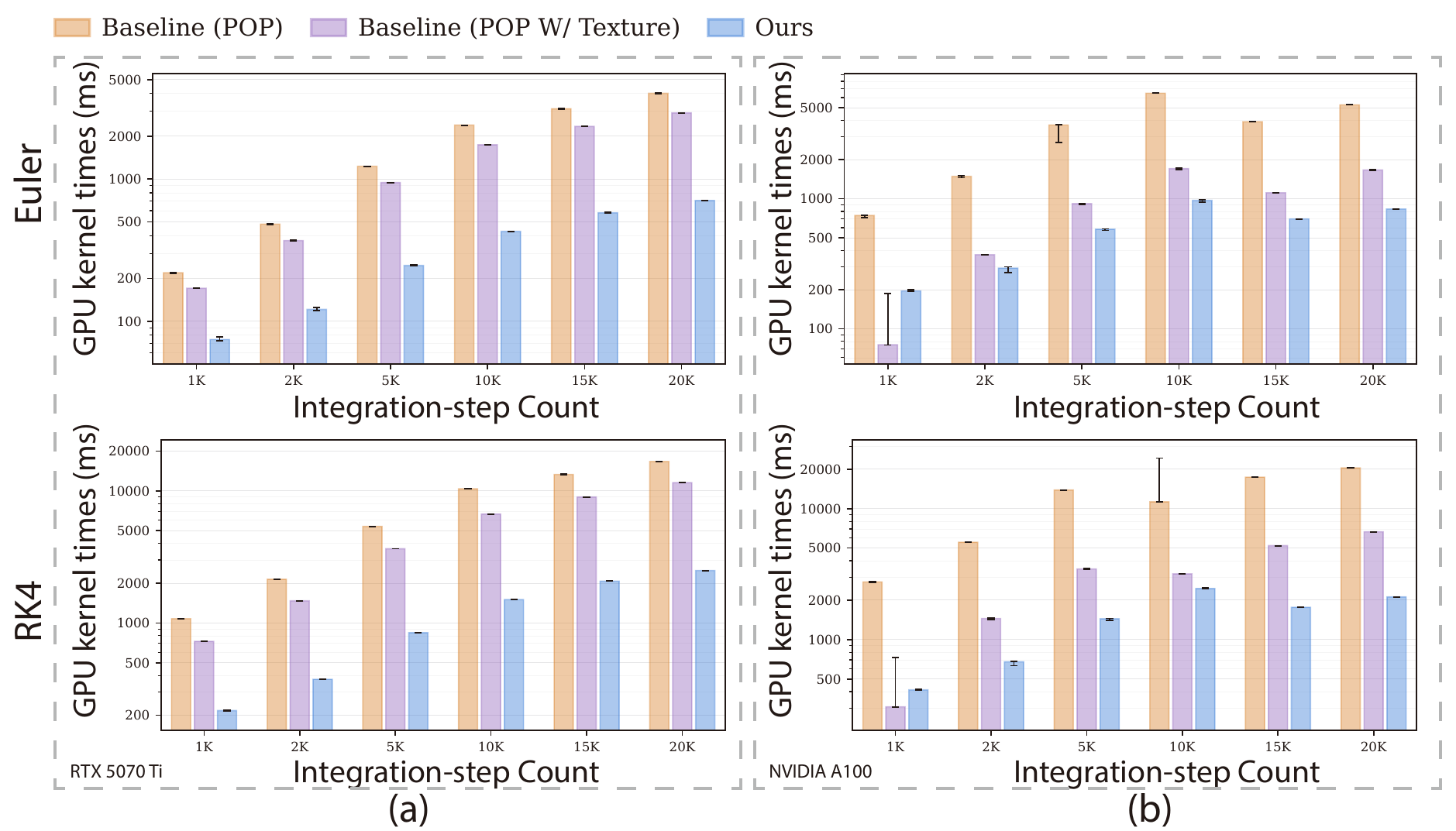}
    \caption{GPU kernel-time distributions under increasing maximum integration-step count on the Nyx vector field. Columns report (a) the NVIDIA GeForce RTX 5070 Ti Laptop GPU and (b) the NVIDIA A100 GPU, while rows report Euler and RK4 integration.}
    \label{fig:max_steps_results}
\end{figure}

\textcolor{myred}{\textbf{Integration-Length Experiment.} The integration-length experiment evaluates whether Co-DATA maintains a GPU-kernel performance advantage as the maximum integration work per particle increases. Every configuration traces one million particles through the $512^3$ Nyx vector field and varies the maximum integration-step count among 1K, 2K, 5K, 10K, 15K, and 20K. Baseline (GM-POP) , Baseline (TM-POP), and Co-DATA use identical initial particle positions, integration methods, step sizes, maximum integration-step counts, and termination criteria within every configuration. The evaluation covers Euler and RK4 integration on the RTX 5070 Ti Laptop GPU and NVIDIA A100 GPU. Every box plot summarizes 100 timed runs following 20 warm-up runs.}

\textcolor{myred}{As shown in \Cref{fig:max_steps_results}, Co-DATA achieves the lowest median GPU kernel time at every integration-step limit on the RTX 5070 Ti and from 2K steps onward on the A100. On the RTX 5070 Ti, Co-DATA achieves maximum speedups of $5.67\times$ for Euler and $6.90\times$ for RK4 over Baseline (GM-POP). On the A100, Co-DATA achieves maximum speedups of $6.67\times$ for Euler and $9.87\times$ for RK4 over Baseline (GM-POP). Co-DATA also outperforms texture-based POP from 2K to 20K steps on both GPUs. At 1K steps on the A100, texture-based POP requires 75.4~ms for Euler and 306.5~ms for RK4, compared with 195.6~ms and 412.7~ms for Co-DATA. The short trajectories provide insufficient blocklet-local integration work to amortize Co-DATA’s task-grouping, queue-management, and field-staging costs, while Texture-POP directly samples the field through the texture path. Co-DATA becomes faster than Texture-POP from 2K steps onward for both Euler and RK4. }


\begin{table*}[t]
\centering

\caption{GPU kernel time for CUDA POP, texture-based POP,
iterative spatial binning, texture-based spatial binning,
and Co-DATA.}
\label{tab:appendix_spatial_binning}
\resizebox{\textwidth}{!}{%
\begin{tabular}{llccccc}
\toprule
Method & Dataset & Baseline (GM-POP)  & Baseline (TM-POP) &
Baseline (SM-SB)  & Baseline (TM-SB)  &
Ours  \\
\midrule
\multirow{3}{*}{Euler}
& Half Cylinder & 1671.0 ms & 1567.3 ms & 368.6 ms & 290.2 ms & \textbf{279.3} ms \\
& CTBL          & 2068.3 ms & 1773.8 ms & 432.0 ms & 365.5 ms & \textbf{323.1} ms \\
& Tangaroa      & 1544.9 ms & 1199.4 ms & 614.0 ms & 569.2 ms & \textbf{363.9} ms \\
\midrule
\multirow{3}{*}{RK4}
& Half Cylinder & 7398.4 ms & 5955.3 ms & 1434.8 ms & 1083.7 ms & \textbf{1040.5} ms \\
& CTBL          & 9084.4 ms & 6745.4 ms & 1614.3 ms & 1296.7 ms & \textbf{1196.0} ms \\
& Tangaroa      & 6691.6 ms & 4684.6 ms & 2110.5 ms & 1925.9 ms & \textbf{1340.8} ms \\
\bottomrule
\end{tabular}%
}
\end{table*}

\begin{figure}[t]
    \centering
    \includegraphics[width=\columnwidth]{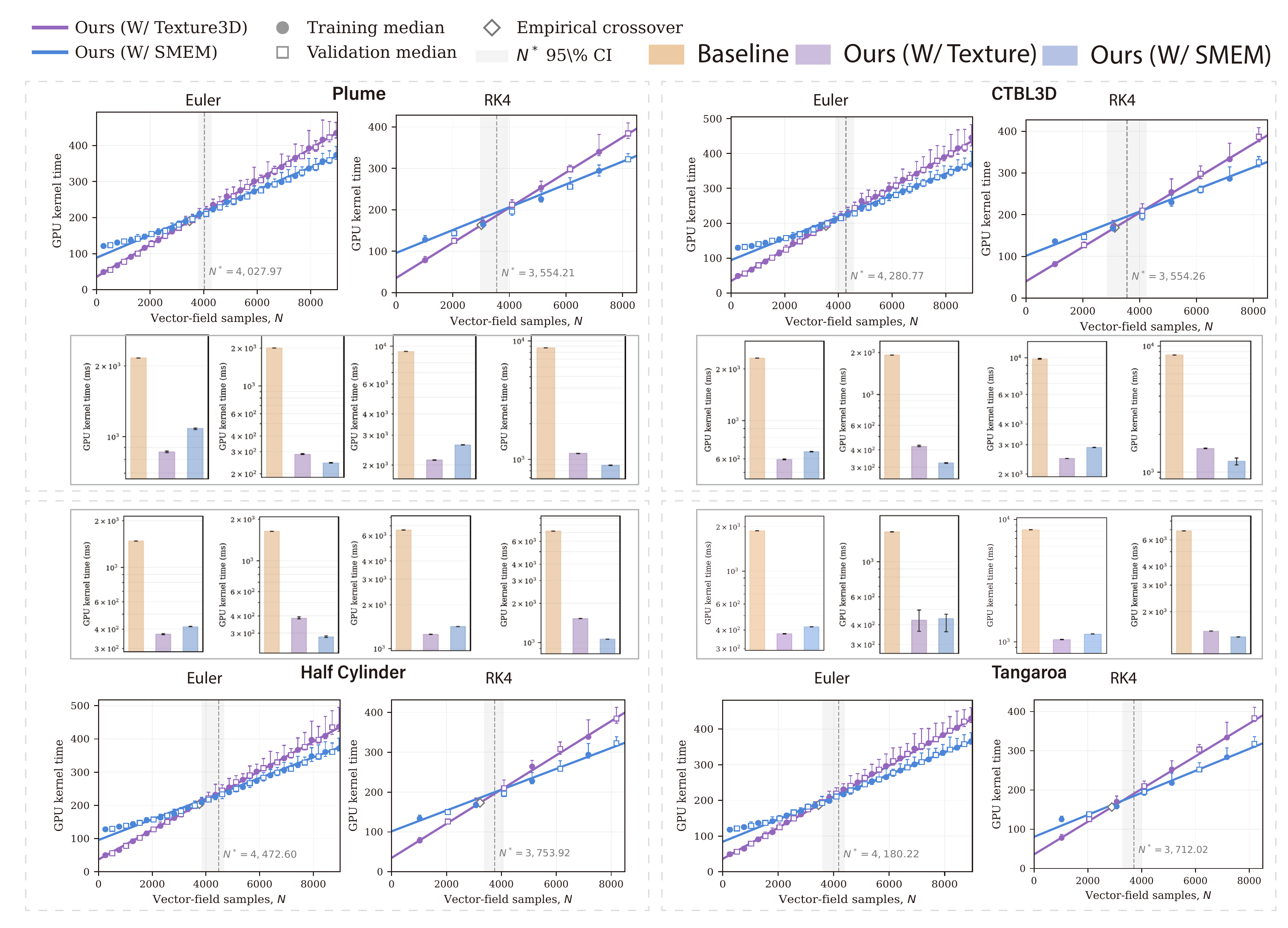}
    \caption{\textcolor{myred}{Texture3D and shared-memory cost models with end-to-end validation on four vector fields. Regression panels report the fitted costs, held-out validation measurements, predicted crossovers, and bootstrap 95\% confidence intervals for Euler and RK4 integration. Bar chart compare Baseline POP, Co-DATA with Texture3D, and Co-DATA with shared-memory staging on both sides of every predicted crossover.}}
    \label{fig:appendix_texture_smem_crossover}
\end{figure}

\textcolor{myred}{\textbf{Texture3D--Shared-Memory Selection.}
The selection experiment determines when Co-DATA should sample the vector field through Texture3D or cooperatively stage the field data in shared memory. Texture3D provides a strong alternative to direct global-memory sampling because particle tracing repeatedly accesses spatially adjacent field values. Every trilinear interpolation reads eight neighboring grid points from a read-only vector field. CUDA texture and surface reads use a cache optimized for spatial locality, allowing neighboring field requests to reduce device-memory traffic and achieve higher bandwidth than poorly coalesced global-memory accesses. Dedicated texture-addressing hardware also removes array-address calculations from the particle-integration kernel. Texture3D therefore accelerates POP execution without changing the one-particle-per-thread scheduling strategy or introducing cooperative loading and synchronization. Texture3D reads field values through the texture unit without cooperatively loading a blocklet, whereas shared memory first loads the blocklet and then serves repeated field samples from the resident tile. Based on the empirical study below, we model the cost with a linear model as
\begin{equation}
    T_{\mathrm{tex}}(N)=a_{\mathrm{tex}}+b_{\mathrm{tex}}N,
    \qquad
    T_{\mathrm{smem}}(N)=a_{\mathrm{smem}}+b_{\mathrm{smem}}N,
\end{equation}
where $N=Pks$ denotes the number of vector-field samples, $P$ denotes the number of particles, $k$ denotes the number of integration steps, and $s$ equals one for Euler and four for RK4. The controlled experiment varies $N$ while fixing the blocklet size, ghost width, CUDA worker configuration, and number of field-loading operations. The regression uses the medians of 20 paired measurements, while independent measurements collected at unseen values of $N$ and with a different random seed validate the fitted models.
}

\textcolor{myred}{As shown in \Cref{fig:appendix_texture_smem_crossover}, the fitted models place the Texture3D--shared-memory crossover between 3554 and 4473 vector-field samples across four vector fields and two integration methods. The Euler crossovers are 4028 samples for Plume, 4281 for CTBL3D, 4473 for Half Cylinder, and 4180 for Tangaroa. The RK4 crossovers are 3554 samples for Plume, 3554 for CTBL3D, 3754 for Half Cylinder, and 3712 for Tangaroa. Texture3D produces the lower measured execution time below the corresponding crossover, while shared-memory staging produces the lower measured execution time above the crossover. The end-to-end bar charts evaluate configurations on both sides of every crossover using 100 timed runs following 20 warm-up runs.}

\begin{algorithm}[H]
    \caption{Initial Blocklet Density Rule}
    \label{alg:density_selector}
    \small
    \begin{algorithmic}[1]
        \State \textbf{Input:} Initial particle-state array $P_0$, threshold $\rho_0^*$
        \State \textbf{Output:} Selected execution method
        \State $(N_0,B_0^+) \gets \textsc{MeasureInitialDistribution}(P_0)$
        \State $\rho_0 \gets N_0/B_0^+$
        \If{$\rho_0 < \rho_0^*$}
            \State \Return \textsc{POP}
        \Else
            \State \Return \textsc{CoDATA}
        \EndIf
    \end{algorithmic}
\end{algorithm}

Algorithm~\ref{alg:density_selector} selects the execution method from the initial particle distribution. Lines 3--4 count the initial tasklets and initially nonempty blocklets before computing $\rho_0$. Lines 5--9 select POP below $\rho_0^*$ and Co-DATA at or above $\rho_0^*$.

\begin{figure}[!htb]
    \centering
    \includegraphics[width=\linewidth]{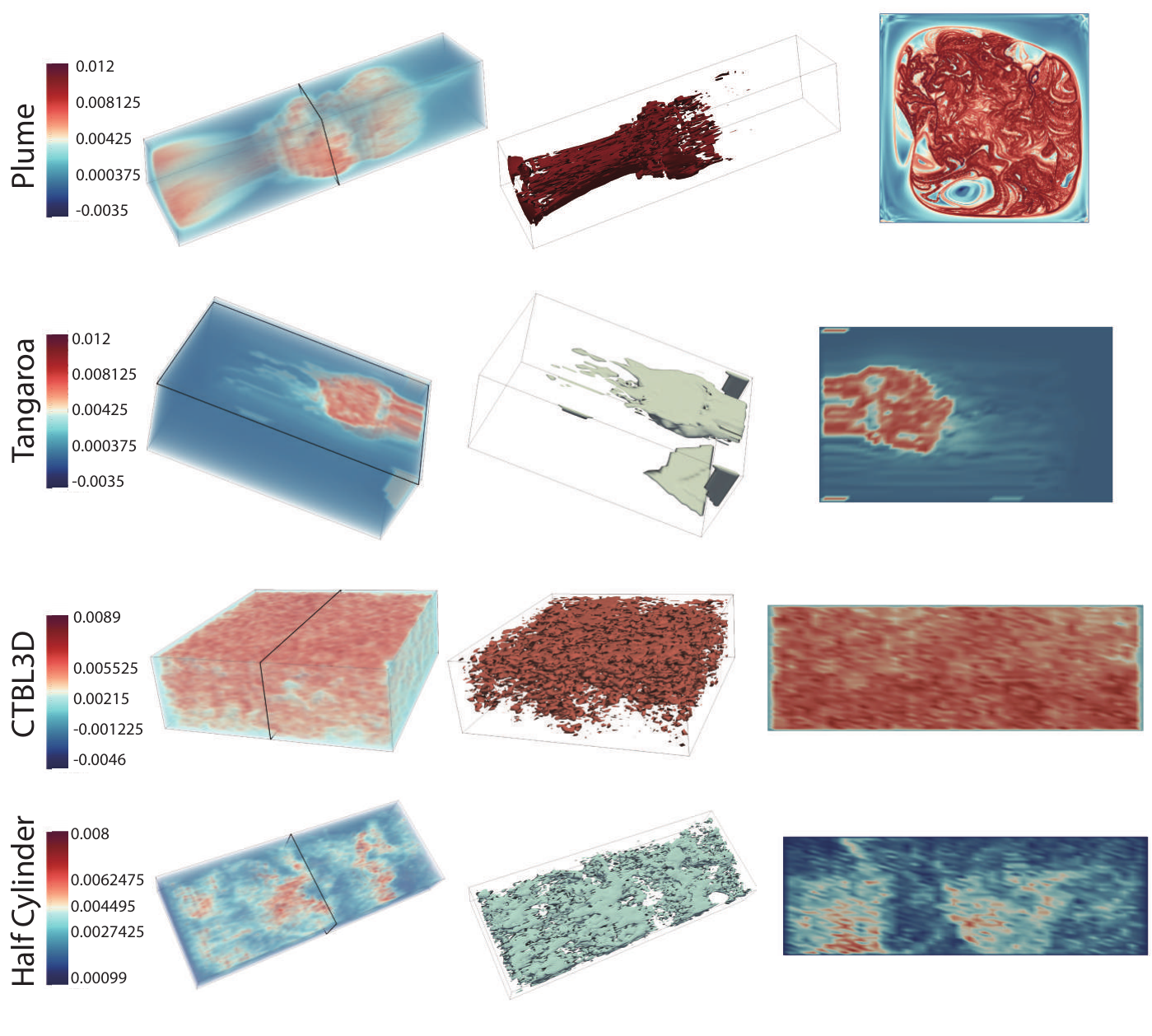}
    \caption{FTLE fields derived from particle trajectories in the Buoyant Plume, Tangaroa, Cloud-topped Boundary Layer, and Half Cylinder datasets. Rows correspond to the four datasets. The left column presents the three-dimensional FTLE scalar field, the center column extracts representative high-FTLE structures, and the right column shows a planar FTLE view. }
    \label{fig:FTLE}
\end{figure}

\section{More Case Study: Finite-Time Deformation Analysis}

\textbf{Analysis Requirement.}  FTLE analysis identifies flow regions containing strong separation between initially neighboring particle trajectories. An FTLE field measures the exponential separation rate over a finite integration interval. Elevated FTLE ridges commonly expose transport barriers and candidate Lagrangian coherent structures that individual streamlines cannot isolate reliably.

\textbf{Co-DATA Execution.} FTLE computation places a dense and regularly organized particle set in the vector-field domain, integrates every particle over the selected interval, and estimates local flow-map deformation from neighboring final positions. Dense seeding creates many tasklets that initially access common blocklets. Trajectory separation subsequently moves neighboring tasklets into different blocklets, requiring repeated tasklet migration throughout the integration. We chose the same configuration as \Cref{tab:particle_count_results}, and we selected a particle count of 500K to generate dense particle trajectories.

\textbf{Analysis Result.} The FTLE results in \Cref{fig:FTLE} expose dataset-specific finite-time separation structures. Buoyant Plume produces connected high-FTLE structures around the expanding plume. Tangaroa produces concentrated structures around the geometry and downstream wake. CTBL3D produces distributed separation structures throughout the turbulent domain. Half Cylinder produces elongated structures associated with wake development behind the cylinder.

\section{Implementation Details}

\begin{figure}[!htb]
    \centering
    \includegraphics[width=\linewidth]{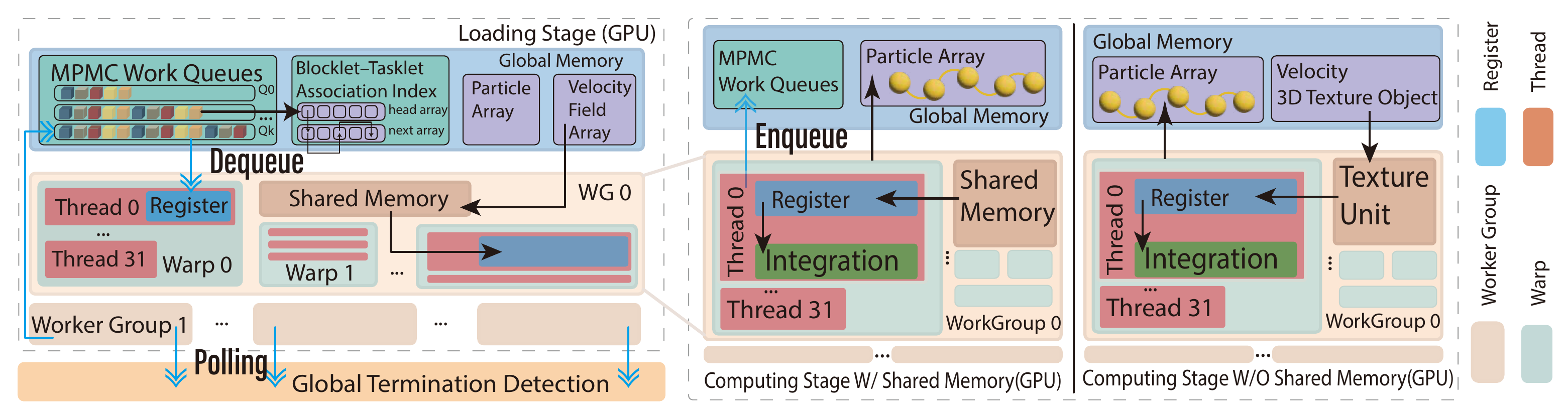}
    \caption{Detailed CUDA realization of Co-DATA. Left: worker groups dequeue blocklets from multiple MPMC work queues, load tasklet batches from the blocklet--tasklet association index, and stage ghost-padded blocklets in shared memory. Center: threads integrate particles from the shared-memory tile and enqueue destination blocklets after migration. Right: blocklets with fewer tasklets switch to texture-memory integration, where each thread advances one particle to completion through surface reads from a CUDA array. Idle worker groups poll the global termination counter.}
    \label{fig:workflow_detail}
\end{figure}
As shown in \Cref{fig:workflow_detail} details the CUDA realization of Co-DATA, including the global-memory data structures, the loading stage, and the shared-memory and texture-memory computing stages. The following paragraphs describe each operation shown in the figure.
\textcolor{myred}{\textbf{MPMC Work Queue Operations.} The work-queue collection in Algorithm~1 consists of multiple bounded multiple-producer, multiple-consumer ring buffers in the CUDA implementation. Multiple queues distribute enqueue and dequeue operations to reduce contention on queue position counters. Tasklet-migration operations produce blocklet identifiers, and persistent worker groups consume blocklet identifiers. Each queue uses two GPU global-memory arrays: a work-item array stores one blocklet identifier in every slot, and a sequence-number array records the publication state and reuse generation of every slot. Two atomically updated position counters per queue reserve enqueue and dequeue positions. \textsc{Enqueue} selects a queue, reserves one ring-buffer position with an atomic compare-and-swap operation, writes the blocklet identifier, and publishes the completed entry through the corresponding sequence number. \textsc{Dequeue} selects a queue, reserves one published position with an atomic compare-and-swap operation, reads the blocklet identifier, and advances the corresponding sequence number for later slot reuse. A per-blocklet atomic flag prevents duplicate pending entries while allowing a processed blocklet to enter a queue again after additional tasklet arrival.}

\textcolor{myred}{\textbf{Termination Check.} Persistent worker groups determine global completion by polling a device-wide atomic counter, \texttt{activeParticleCount}, initialized to the number of seed particles. Each worker group repeatedly attempts to dequeue a pending blocklet from the MPMC work queues and processes the blocklet when available. After an unsuccessful dequeue, the worker group reads the counter through \texttt{atomicAdd(activeParticleCount, 0)} without changing the counter value. A zero count allows the worker group to exit because all particles have terminated. A nonzero count causes the worker group to back off through \texttt{\_\_nanosleep(64)} before retrying the dequeue operation. In both shared-memory and texture-based integration, each particle decrements the counter exactly once through \texttt{atomicSub(activeParticleCount, 1)} upon leaving the field domain, falling below the velocity threshold, or reaching the maximum integration-step count. Blocklet migration and switching to texture-based integration do not decrement the counter.}

\textcolor{myred}{\textbf{Tasklet Association Operations.} The \textsc{LoadTaskletBatch}, \textsc{HasPendingTasklets}, and \textsc{Push} operations access blocklet-indexed tasklet lists stored in GPU global memory. A head array stores 32 independently updated list heads for every blocklet, and a next-index array stores one successor identifier for every tasklet. \textsc{LoadTaskletBatch} atomically detaches list entries and copies at most $M$ tasklet identifiers into the worker-local batch. \textsc{HasPendingTasklets} reports tasklet identifiers remaining after the bounded load. During shared-memory integration, \textsc{Push} writes the tasklet successor before publishing the new list head through an atomic compare-and-swap operation. The first tasklet associated with an inactive blocklet activates the per-blocklet flag and invokes \textsc{Enqueue}; later tasklets observe the active flag and avoid duplicate blocklet work items. Particles switched to texture-based integration no longer update blocklet associations when crossing blocklet boundaries.}

\textcolor{myred}{\textbf{Field-Blocklet Loading.} The \textsc{LoadFieldBlocklet} operation cooperatively loads a ghost-padded field tile during the shared-memory stage. Every CUDA thread copies strided field samples from the global vector-field array into the worker-local shared-memory array. A worker-wide synchronization barrier prevents interpolation before completion of all assigned copies. The texture stage bypasses field-tile loading and reads the velocity field from a CUDA array through integer-indexed surface reads.}

\textcolor{myred}{\textbf{Integration-Stage Switching.} Co-DATA uses the number of tasklets associated with a blocklet to select the integration path within the persistent GPU kernel. A blocklet with more than four tasklets uses cooperative shared-memory field staging. When a blocklet contains four or fewer tasklets, the worker group switches the associated particles to texture-based integration. The threshold of four tasklets was selected experimentally to avoid repeated field-tile loading and migration when few particles remain available to reuse the staged samples. Each particle switched to texture-based integration remains assigned to one thread until completion, regardless of subsequent blocklet crossings.}

\textcolor{myred}{\textbf{Tasklet Integration.} The \textsc{Integrate} operation loads one particle state from the global particle array into thread-local registers, evaluates the configured Euler or RK4 integration step, increments the integration-step index, evaluates termination conditions, and writes requested trajectory samples. During the shared-memory stage, software trilinear interpolation reads the resident field tile. An interpolation stencil extending beyond the resident tile reads the complete vector field from GPU global memory. Integration stops when the particle completes or leaves the assigned blocklet. During the texture stage, FP32 software interpolation over integer-indexed surface reads supplies velocity values, and each thread advances the assigned particle until a termination condition is reached. Blocklet crossings do not interrupt texture-based integration. The final particle state is written to the global particle array.}

\textcolor{myred}{\textbf{Tasklet Migration.} During the shared-memory stage, \textsc{Migrate} stores the updated particle state in the global particle array and pushes the tasklet identifier into the destination blocklet association list. The first tasklet activating an inactive destination blocklet changes the per-blocklet atomic flag and enqueues the destination blocklet identifier through the MPMC queue collection. Atomic flag acquisition prevents duplicate pending work items for the same destination blocklet. During the texture stage, particles cross blocklet boundaries without tasklet migration or destination-blocklet enqueue operations.}

\end{document}